\documentclass[
    aps,
    prd,
    reprint,
    superscriptaddress,
    nofootinbib
]{revtex4-2}

\usepackage{amsmath}
\usepackage{amssymb}
\usepackage{amsfonts}
\usepackage{graphicx}
\usepackage{bm}
\usepackage{xcolor}

\usepackage[
    colorlinks=true,
    citecolor=red,
    linkcolor=blue,
    urlcolor=blue
]{hyperref}

\begin{document}

\title{Lyapunov stability of geodesics, shadow and quasinormal modes of a Schwarzschild black hole with a global monopole}

\author{Balendra Pratap Singh$^{a}$}
\email{balendrap.singh@ddn.upes.ac.in}
\affiliation{$^{a}$ Department of Physics, Applied Science Cluster, SOAE, UPES, Energy Acres, Bidholi, Via Prem Nagar, Dehradun, Uttarakhand, 248007, India}

\begin{abstract}
We study the stability of timelike and null geodesics of the Schwarzschild black hole with global monopole charge $\mu$, and we use the results to discuss its shadow and quasinormal modes. The black hole horizon exists only for $\mu<1/\sqrt{8\pi}$. We derive the effective potential for massive and massless particles from the Lagrangian and the Killing vectors, and we classify each circular orbit by its Lyapunov exponent. Timelike circular orbits exist outside the photon sphere $r_{\rm ph}=3M/(1-8\pi\mu^{2})$ and are stable only beyond the innermost stable circular orbit at $r_{\rm ISCO}=6M/(1-8\pi\mu^{2})$. The null circular orbit is unstable for every $\mu$, with Lyapunov exponent $\lambda=(1-8\pi\mu^{2})^{2}/(3\sqrt{3}M)$, and the ratio of $\lambda$ to the orbital angular velocity is $\sqrt{1-8\pi\mu^{2}}$, which differs from its Schwarzschild value of one. We  show that the metric is Schwarzschild with a rescaled mass and time and a solid-angle deficit. This explains the scaling of all orbital quantities, and it gives the shadow radius for a distant static observer and an exact map between the quasinormal modes of a test scalar field and the Schwarzschild spectrum. The eikonal frequencies agree with those predicted by the photon sphere. Comparing the shadow with the Event Horizon Telescope observations of Sgr A* and M87*, and assuming that $M$ is the dynamical mass, gives the one-sided $95\%$ limits $\mu\lesssim0.068$ and $\mu\lesssim0.099$, respectively. We compare our results with general relativity, Reissner--Nordstr\"om, Schwarzschild--de Sitter and bumblebee black holes.
\end{abstract}

\maketitle

\section{Introduction}
\label{sec:intro}

Black holes are the cleanest laboratories for gravity in the strong-field regime. The detection of gravitational waves from binary black hole mergers~\cite{LIGO:2016} and the horizon-scale images of M87* and Sgr A* obtained by the Event Horizon Telescope (EHT)~\cite{EHT:M87I,EHT:SgrAI} now allow the geometry around a black hole to be tested directly. The observed sizes of the two rings agree with the Kerr prediction within the present uncertainties~\cite{EHT:M87VI,EHT:SgrAVI}, and they have already been turned into constraints on a wide range of metrics and gravity theories~\cite{EHT:SgrAVI,Vagnozzi:2023}. It is therefore useful to know how the quantities that these observations probe, namely horizons, photon spheres, orbits, shadows and ringdown frequencies, change when the black hole is not the vacuum Schwarzschild or Kerr solution.

One natural deformation comes from topological defects. They are expected to form in symmetry-breaking phase transitions in the early Universe~\cite{Kibble:1976}, and a global monopole arises when a global $O(3)$ symmetry is broken to $U(1)$. Barriola and Vilenkin showed that the gravitational field outside the core of such a monopole is characterized by a solid-angle deficit, and the spacetime is not asymptotically flat~\cite{Barriola:1989hx}. Its gravitational effects differ from those of ordinary matter~\cite{Harari:1990}. If a black hole forms around a global monopole, or if the monopole core is swallowed by one, the result is the Schwarzschild black hole with global monopole charge, which Dadhich, Narayan and Yajnik obtained by relaxing the condition of asymptotic flatness and for which they studied particle orbits and Hawking radiation~\cite{Dadhich:1997}. The metric function is $f(r)=1-8\pi\mu^{2}-2M/r$, where $\mu$ is the monopole parameter, and a black hole horizon exists only for $\mu<1/\sqrt{8\pi}$. Global monopoles have also been studied in $f(R)$ gravity~\cite{fR_monopole}, with a nonminimal coupling to gravity~\cite{Nucamendi:2000,nonminimal_monopole}, and in Einstein-bumblebee gravity with spontaneous Lorentz-symmetry breaking~\cite{Casana:2018}. For black holes with a global monopole in the bumblebee theory, the quasinormal modes and late-time tails of scalar, Dirac and Maxwell fields~\cite{Zhang:2023,Malik:2023} and the strong lensing and shadow~\cite{Vishvakarma:2025} have been investigated.

The observables mentioned above are controlled by geodesics. Null geodesics determine the photon sphere, the critical impact parameter and the shadow~\cite{Perlick:2022,Gralla:2019}, and timelike geodesics determine the circular orbits and the innermost stable circular orbit (ISCO). The stability of such orbits can be quantified by Lyapunov exponents~\cite{Cardoso:2008bp, Giri:2026pna}, which measure the rate at which nearby trajectories diverge. For the unstable circular photon orbit, the Lyapunov exponent and the orbital angular velocity are related to the eikonal quasinormal frequencies that determine the ringdown of the black hole~\cite{Cardoso:2008bp,Konoplya:2011}. This relation was derived for asymptotically flat spacetimes and is known to fail for some perturbations in other theories of gravity~\cite{Konoplya:2017}, so it is of interest to test it on a spacetime that is not asymptotically flat. The calculation of shadows in such spacetimes also needs particular care, because the angular size seen by an observer depends on the observer's position and normalization of time~\cite{Perlick:2022}.

In this paper, we study the stability of timelike and null geodesics of the Schwarzschild black hole with global monopole charge by means of the Lyapunov exponent, and we use the results to discuss the shadow and the quasinormal modes. We derive the effective potential for both massive and massless particles from the Lagrangian and the Killing vectors, find the circular orbits, the photon sphere and the ISCO, and classify each orbit according to its Lyapunov stability. We compare the results with general relativity and with other black holes with closed-form metric functions, namely Reissner--Nordstr\"om, Schwarzschild--de Sitter and the Schwarzschild-like bumblebee black hole. We show that the metric is Schwarzschild with a rescaled mass and time and a solid-angle deficit, and we use this to obtain the shadow for a static observer and to relate the quasinormal modes of a test scalar field to the Schwarzschild spectrum. Finally, we compare the shadow with the EHT observations of M87* and Sgr A* to obtain bounds on $\mu$.

The paper is organized as follows. In Sec.~\ref{sec:spacetime}, we introduce the spacetime and its horizon structure. In Sec.~\ref{sec:geodesics}, we derive the geodesic equations and the effective potential and present the Lyapunov criterion for circular orbits. Sections~\ref{sec:timelike} and \ref{sec:null} study the stability of timelike and null geodesics and compare with other black holes. Section~\ref{sec:shadow} computes the shadow and the constraints from EHT observations, and Sec.~\ref{sec:qnm} the quasinormal modes. Section~\ref{sec:discussion} discusses the results and Sec.~\ref{sec:conclusions} concludes. We use units with $G=c=1$.

\section{Black hole spacetime and horizon structure}
\label{sec:spacetime}

Global monopoles are topological defects that form when a global $O(3)$ symmetry is spontaneously broken to $U(1)$ in a phase transition in the early Universe~\cite{Kibble:1976,VilenkinShellard}. Outside the core, a global monopole of symmetry-breaking scale $\eta$ has the energy density $\rho\simeq\eta^{2}/r^{2}$ and the radial pressure $p_r\simeq-\rho$, so its total energy grows linearly with the distance. Barriola and Vilenkin showed that its exterior gravitational field is described by a metric with a solid-angle deficit and a constant shift of the lapse function~\cite{Barriola:1989hx}, and that its gravitational effects differ from those of ordinary matter~\cite{Harari:1990}. The black hole obtained when such a monopole is placed in a Schwarzschild background was found by Dadhich, Narayan and Yajnik~\cite{Dadhich:1997}. In units $G=c=1$, it is described by the line element
\begin{equation}
ds^{2}=-f(r)\,dt^{2}+\frac{dr^{2}}{f(r)}+r^{2}\left(d\theta^{2}+\sin^{2}\theta\,d\phi^{2}\right),
\label{eq:metric}
\end{equation}
with the lapse function
\begin{equation}
f(r)=1-\frac{2M}{r}-8\pi\mu^{2},
\label{eq:f}
\end{equation}
where $M$ is the mass parameter, $r$ is the radial coordinate, and $\mu$ is the global monopole charge parameter, which plays the role of the symmetry-breaking scale $\eta$ in these units. We also write $a\equiv1-8\pi\mu^{2}$, so that $f(r)=a-2M/r$. For $\mu\to0$ the metric reduces to the Schwarzschild solution. For $\mu\neq0$ it is not asymptotically flat, since $f(r)\to a<1$ as $r\to\infty$, and a sphere of proper radius $\ell=r/\sqrt{a}$ has the area $4\pi a\,\ell^{2}$, smaller than in flat space by the factor $a$ (the solid-angle deficit). For a monopole formed at the grand-unification scale, $\eta\sim10^{16}$ GeV, the parameter $8\pi\mu^{2}=8\pi\eta^{2}/m_{\rm Pl}^{2}$ is of order $10^{-5}$~\cite{Barriola:1989hx}, but in this work we explore the full range of $\mu$ to display the trends. The Schwarzschild black hole with global monopole charge has also been generalized to $f(R)$ gravity~\cite{fR_monopole}, to nonminimal couplings~\cite{nonminimal_monopole} and to Einstein-bumblebee gravity~\cite{Zhang:2023,Malik:2023}.

The event horizon is found from $g_{tt}=-f(r)=0$, which gives the single horizon
\begin{equation}
r_h=\frac{2M}{1-8\pi\mu^{2}}=\frac{2M}{a}.
\label{eq:horizon}
\end{equation}
For $\mu=0$, this reduces to the Schwarzschild radius $r_h=2M$. As the monopole parameter $\mu$ increases, the horizon moves outward, and it diverges as $8\pi\mu^{2}\to1$. A finite event horizon therefore exists only if $8\pi\mu^{2}<1$, which imposes the upper bound
\begin{equation}
\mu<\mu_{\max}=\frac{1}{\sqrt{8\pi}}\approx0.1995.
\label{eq:mumax}
\end{equation}
For $\mu\geq\mu_{\max}$ we have $a\leq0$ and $f(r)<0$ for all $r>0$, so there is no horizon and no static region, and the spacetime does not describe a black hole. Throughout this work, we therefore restrict $\mu$ to the range $0\leq\mu<1/\sqrt{8\pi}$.

The surface gravity of the horizon is
\begin{equation}
\kappa=\frac{f'(r_h)}{2}=\frac{M}{r_h^{2}}=\frac{(1-8\pi\mu^{2})^{2}}{4M},
\label{eq:kappa}
\end{equation}
so that the Hawking temperature~\cite{Hawking:1975} is $T=\kappa/2\pi=a^{2}/(8\pi M)$, which is the Schwarzschild value reduced by the factor $a^{2}$, in agreement with the scaling reported in Ref.~\cite{Dadhich:1997}. The horizon area is $A=4\pi r_h^{2}=16\pi M^{2}/a^{2}$, and the Bekenstein--Hawking entropy~\cite{Bekenstein:1973,Hawking:1975} $S=A/4=4\pi M^{2}/a^{2}$ satisfies $dM=T\,dS$. Both $r_h$ and $S$ diverge, and both $\kappa$ and $T$ vanish, as $\mu\to\mu_{\max}$.

\begin{figure*}[t]
    \centering
    \includegraphics[width=\textwidth]{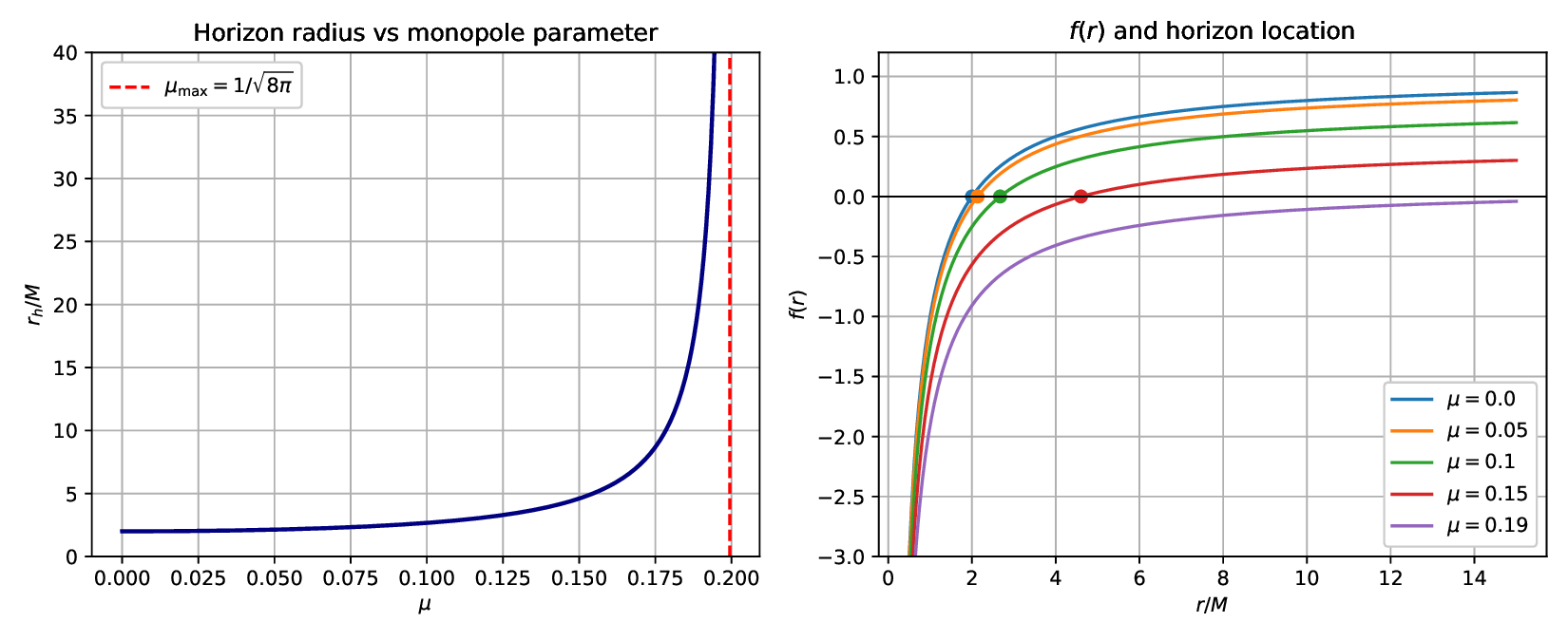}
    \caption{Horizon structure of the Schwarzschild black hole with a global monopole charge for $M=1$. \textit{Left panel:} the horizon radius $r_h/M$ as a function of the monopole parameter $\mu$. The dashed red line marks the upper bound $\mu_{\max}=1/\sqrt{8\pi}\approx0.1995$. \textit{Right panel:} the metric function $f(r)$ for different values of $\mu$, where the dots mark the horizon locations.}
    \label{fig:horizon}
\end{figure*}

Figure~\ref{fig:horizon} shows the horizon structure of the black hole, and Table~\ref{tab:horizon} lists the corresponding numerical values for $M=1$. In the left panel of Fig.~\ref{fig:horizon}, the horizon radius $r_h$ is plotted against the monopole parameter $\mu$. For $\mu=0$, we recover the Schwarzschild value $r_h=2M$. As $\mu$ increases, $r_h$ grows slowly at first: it increases from $2.0000M$ at $\mu=0$ to $2.1340M$ at $\mu=0.05$ and $2.6714M$ at $\mu=0.10$. It then rises sharply, reaching $4.6029M$ at $\mu=0.15$ and $10.7701M$ at $\mu=0.18$, and diverges as $\mu\to\mu_{\max}$ (dashed red line). Beyond this limit, no horizon exists. In the right panel, the metric function $f(r)$ is plotted for several values of $\mu$. Each curve crosses zero at a single point, which marks the event horizon. As $\mu$ increases, the crossing point shifts to larger $r$, which confirms that the monopole charge enlarges the black hole horizon. The curves also saturate at the lower asymptotic value $f(\infty)=1-8\pi\mu^{2}<1$, so for $\mu$ close to $\mu_{\max}$ the function $f(r)$ rises very slowly from the horizon and remains small over a wide range of $r$.

\begin{figure}[t]
    \centering
    \includegraphics[width=\columnwidth]{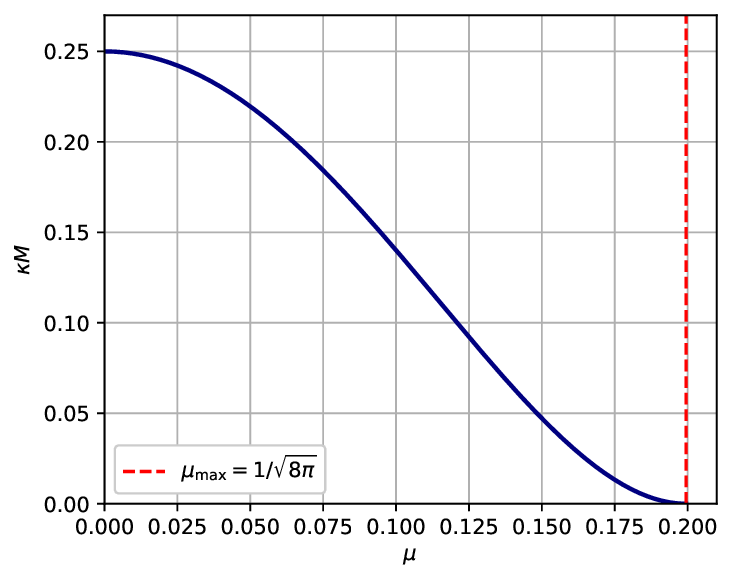}
    \caption{Surface gravity $\kappa M$ as a function of the monopole parameter $\mu$ for the Schwarzschild black hole with a global monopole charge. The dashed red line marks $\mu_{\max}=1/\sqrt{8\pi}\approx0.1995$.}
    \label{fig:kappa}
\end{figure}

The surface gravity of Eq.~\eqref{eq:kappa} is shown in Fig.~\ref{fig:kappa}. It decreases monotonically from the Schwarzschild value $\kappa M=1/4$ at $\mu=0$ to zero at $\mu=\mu_{\max}$, and Table~\ref{tab:horizon} gives $\kappa M=0.2500$ for $\mu=0$ and $\kappa M=0.0086$ for $\mu=0.18$. The black hole therefore becomes colder as the monopole charge increases, and it approaches a zero-temperature state at the upper limit of $\mu$.

\begin{table}[t]
    \caption{Horizon structure of the Schwarzschild black hole with a global monopole charge for $M=1$. The horizon radius is $r_h=2M/(1-8\pi\mu^{2})$ and the surface gravity is $\kappa=f'(r_h)/2$.}
    \label{tab:horizon}
    \begin{ruledtabular}
    \begin{tabular}{cccc}
        $\mu$ & $8\pi\mu^{2}$ & $r_h/M$ & $\kappa M$ \\
        \hline
        0.00 & 0.0000 & 2.0000  & 0.2500 \\
        0.05 & 0.0628 & 2.1340  & 0.2196 \\
        0.10 & 0.2513 & 2.6714  & 0.1401 \\
        0.12 & 0.3619 & 3.1343  & 0.1018 \\
        0.15 & 0.5655 & 4.6029  & 0.0472 \\
        0.18 & 0.8143 & 10.7701 & 0.0086 \\
        0.19 & 0.9073 & 21.573  & 0.0021 \\
    \end{tabular}
    \end{ruledtabular}
\end{table}

\section{Geodesic equations, effective potential and Lyapunov criterion}
\label{sec:geodesics}

The motion of a test particle can be analyzed using the spacetime metric in Eq.~\eqref{eq:metric}. The geodesics follow from the Lagrangian
\begin{equation}
\mathcal{L}=\frac{1}{2}\,g_{\mu\nu}\dot{x}^{\mu}\dot{x}^{\nu}
=\frac{1}{2}\left[-f(r)\,\dot{t}^{2}+\frac{\dot{r}^{2}}{f(r)}
+r^{2}\left(\dot{\theta}^{2}+\sin^{2}\theta\,\dot{\phi}^{2}\right)\right],
\label{eq:lagrangian}
\end{equation}
where the dot denotes differentiation with respect to the affine parameter $\tau$. The Euler--Lagrange equation for $\theta$ is
\begin{equation}
\frac{d}{d\tau}\left(r^{2}\dot{\theta}\right)=r^{2}\sin\theta\cos\theta\,\dot{\phi}^{2},
\end{equation}
which admits the solution $\theta=\pi/2$, $\dot{\theta}=0$. Hence, without loss of generality, the motion is confined to the equatorial plane.

The metric is static and spherically symmetric and therefore admits the Killing vectors
\begin{equation}
\xi^{\mu}=(\partial_{t})^{\mu},
\qquad
\psi^{\mu}=(\partial_{\phi})^{\mu},
\label{eq:killing}
\end{equation}
which satisfy $\nabla_{(\mu}\xi_{\nu)}=0$ and $\nabla_{(\mu}\psi_{\nu)}=0$. For a geodesic with four-velocity $u^{\mu}=\dot{x}^{\mu}$, each Killing vector gives a conserved quantity along the worldline. The conserved energy $E$ and angular momentum $L$ per unit mass are
\begin{equation}
E=-\xi_{\mu}u^{\mu}=-g_{tt}\,\dot{t}=f(r)\,\dot{t},
\label{eq:energy}
\end{equation}
and
\begin{equation}
L=\psi_{\mu}u^{\mu}=g_{\phi\phi}\,\dot{\phi}=r^{2}\sin^{2}\theta\,\dot{\phi}=r^{2}\dot{\phi}.
\label{eq:angularmomentum}
\end{equation}
Equivalently, since $t$ and $\phi$ are cyclic coordinates of $\mathcal{L}$, the Euler--Lagrange equations give $\partial\mathcal{L}/\partial\dot{t}=-E$ and $\partial\mathcal{L}/\partial\dot{\phi}=L$, which reproduce Eqs.~\eqref{eq:energy} and \eqref{eq:angularmomentum}.

The Lagrangian is also conserved along the geodesic, with $2\mathcal{L}=u^{\mu}u_{\mu}=-\varepsilon$, where $\varepsilon=1$ for a massive test particle and $\varepsilon=0$ for a null geodesic. In the equatorial plane, the normalization condition becomes
\begin{equation}
-f(r)\,\dot{t}^{2}+\frac{\dot{r}^{2}}{f(r)}+r^{2}\dot{\phi}^{2}=-\varepsilon .
\end{equation}
Substituting Eqs.~\eqref{eq:energy} and \eqref{eq:angularmomentum} and multiplying by $f(r)$, we obtain the radial equation for both cases,
\begin{equation}
\dot{r}^{\,2}+V_{\mathrm{eff}}(r)=E^{2},
\label{eq:radial}
\end{equation}
where the effective potential is
\begin{equation}
V_{\mathrm{eff}}(r)
=f(r)\left(\varepsilon+\frac{L^{2}}{r^{2}}\right).
\label{eq:effective}
\end{equation}
Explicitly, for the metric function $f(r)=1-8\pi\mu^{2}-2M/r$,
\begin{equation}
V_{\mathrm{eff}}(r)
=\left(1-8\pi\mu^{2}-\frac{2M}{r}\right)\left(\varepsilon+\frac{L^{2}}{r^{2}}\right).
\end{equation}
The two cases are recovered as follows:
\begin{align}
\text{timelike } (\varepsilon=1):\quad & V_{\mathrm{eff}}(r)=f(r)\left(1+\frac{L^{2}}{r^{2}}\right),\\
\text{null } (\varepsilon=0):\quad & V_{\mathrm{eff}}(r)=f(r)\,\frac{L^{2}}{r^{2}}.
\end{align}

Equations~\eqref{eq:radial} and \eqref{eq:effective} can be used to investigate circular orbits and their stability. Circular orbits at $r=r_c$ satisfy
\begin{equation}
\dot{r}=0 \quad\Longrightarrow\quad E^{2}=V_{\mathrm{eff}}(r_c),
\qquad
V_{\mathrm{eff}}'(r_c)=0,
\label{eq:circular}
\end{equation}
and the orbit is stable (unstable) if $V_{\mathrm{eff}}''(r_c)>0$ ($<0$). Writing Eq.~\eqref{eq:radial} as $\dot{r}^{2}=V_r(r)$ with $V_r(r)\equiv E^{2}-V_{\mathrm{eff}}(r)$, the Lyapunov exponent of a circular orbit is~\cite{Cardoso:2008bp}
\begin{equation}
\lambda^{2}=\frac{V_r''(r_c)}{2\,\dot{t}^{2}}
=-\frac{V_{\mathrm{eff}}''(r_c)}{2\,\dot{t}^{2}},
\qquad
\dot{t}=\frac{E}{f(r_c)},
\label{eq:lyapunov}
\end{equation}
where $\lambda^{2}>0$ ($\lambda$ real) corresponds to an unstable orbit, with perturbations growing as $e^{\lambda t}$, and $\lambda^{2}<0$ ($\lambda$ imaginary) corresponds to a stable orbit. We evaluate this criterion separately for timelike and null geodesics in the following sections.

\section{Stability of timelike geodesics}
\label{sec:timelike}

For a massive test particle we set $\varepsilon=1$ in Eq.~\eqref{eq:effective}. Recalling that $a\equiv1-8\pi\mu^{2}$ and $f(r)=a-2M/r$, the effective potential becomes
\begin{equation}
V_{\mathrm{eff}}(r)=f(r)\left(1+\frac{L^{2}}{r^{2}}\right)
=a-\frac{2M}{r}+\frac{aL^{2}}{r^{2}}-\frac{2ML^{2}}{r^{3}}.
\label{eq:Vtimelike}
\end{equation}
Since $0<a\leq 1$ for $0\leq\mu<1/\sqrt{8\pi}$, the potential tends to the constant $V_{\mathrm{eff}}\to a$ as $r\to\infty$, unlike the Schwarzschild case where it tends to unity.

\subsection{Circular orbits}

The first derivative of Eq.~\eqref{eq:Vtimelike} is
\begin{equation}
V_{\mathrm{eff}}'(r)=\frac{2}{r^{4}}\left[M r^{2}-aL^{2}r+3ML^{2}\right].
\label{eq:V1timelike}
\end{equation}
Imposing the circular-orbit condition $V_{\mathrm{eff}}'(r_c)=0$ of Eq.~\eqref{eq:circular} and solving for $L^{2}$, we obtain the angular momentum of a circular orbit,
\begin{equation}
L_c^{2}=\frac{M r_c^{2}}{a r_c-3M}.
\label{eq:Lc}
\end{equation}
Substituting this into $E^{2}=V_{\mathrm{eff}}(r_c)$ gives the energy,
\begin{equation}
E_c^{2}=\frac{(a r_c-2M)^{2}}{r_c\,(a r_c-3M)}.
\label{eq:Ec}
\end{equation}
Both quantities are real and finite only for
\begin{equation}
r_c>r_{\mathrm{ph}}=\frac{3M}{a},
\end{equation}
where $r_{\mathrm{ph}}$ is the radius of the photon sphere. Timelike circular orbits therefore exist only outside the photon sphere, and $E_c$ and $L_c$ diverge as $r_c\to r_{\mathrm{ph}}$. Since $r_{\mathrm{ph}}>r_h=2M/a$, this region always lies outside the event horizon. For $\mu=0$ ($a=1$), Eqs.~\eqref{eq:Lc} and \eqref{eq:Ec} reduce to the Schwarzschild results. At large $r_c$, $E_c^{2}\to a$, so bound orbits require $E^{2}<a$.

The angular velocity of a circular orbit, measured with respect to the coordinate time $t$, is
\begin{equation}
\Omega=\frac{\dot{\phi}}{\dot{t}}=\sqrt{\frac{f'(r_c)}{2r_c}}=\sqrt{\frac{M}{r_c^{3}}},
\end{equation}
which is independent of $\mu$ and has the Keplerian form.

\subsection{Linear stability and the ISCO}

The second derivative of the effective potential is
\begin{equation}
V_{\mathrm{eff}}''(r)=-\frac{4M}{r^{3}}+\frac{6aL^{2}}{r^{4}}-\frac{24ML^{2}}{r^{5}}.
\end{equation}
Evaluating this on a circular orbit using Eq.~\eqref{eq:Lc}, we find
\begin{equation}
V_{\mathrm{eff}}''(r_c)=\frac{2M\,(a r_c-6M)}{r_c^{3}\,(a r_c-3M)}.
\label{eq:V2timelike}
\end{equation}
For $r_c>3M/a$, the denominator is positive, so the sign of $V_{\mathrm{eff}}''(r_c)$ is fixed by $a r_c-6M$. The orbit is therefore
\begin{equation}
\begin{cases}
\text{stable} & \text{for } r_c>\dfrac{6M}{a},\\[2mm]
\text{marginally stable} & \text{for } r_c=\dfrac{6M}{a},\\[2mm]
\text{unstable} & \text{for } \dfrac{3M}{a}<r_c<\dfrac{6M}{a}.
\end{cases}
\end{equation}
The innermost stable circular orbit (ISCO) is thus located at
\begin{equation}
r_{\mathrm{ISCO}}=\frac{6M}{1-8\pi\mu^{2}},
\label{eq:isco}
\end{equation}
with energy and angular momentum
\begin{equation}
E_{\mathrm{ISCO}}=\sqrt{\frac{8a}{9}},
\qquad
L_{\mathrm{ISCO}}=\frac{2\sqrt{3}\,M}{a}.
\label{eq:EL_isco}
\end{equation}
These reduce to $r_{\mathrm{ISCO}}=6M$, $E_{\mathrm{ISCO}}=\sqrt{8/9}$ and $L_{\mathrm{ISCO}}=2\sqrt{3}M$ for $\mu=0$. The global monopole charge pushes the ISCO outward, scaling its radius and angular momentum by $1/a$ and its energy by $\sqrt{a}$, in agreement with the results reported for the monopole spacetime~\cite{fR_monopole,nonminimal_monopole}. Table~\ref{tab:isco} lists the ISCO parameters for several values of $\mu$. Because the spacetime is not asymptotically flat, $1-E_{\mathrm{ISCO}}$ should not be read as a binding-energy efficiency without further specification of the asymptotic normalization.

\begin{table}[t]
    \caption{ISCO parameters of timelike circular geodesics for $M=1$.}
    \label{tab:isco}
    \begin{ruledtabular}
    \begin{tabular}{ccccc}
        $\mu$ & $a=1-8\pi\mu^{2}$ & $r_{\mathrm{ISCO}}/M$ & $E_{\mathrm{ISCO}}$ & $L_{\mathrm{ISCO}}/M$ \\
        \hline
        0.00 & 1.0000 & 6.0000  & 0.9428 & 3.4641 \\
        0.05 & 0.9372 & 6.4023  & 0.9127 & 3.6963 \\
        0.10 & 0.7487 & 8.0142  & 0.8158 & 4.6270 \\
        0.15 & 0.4345 & 13.8087 & 0.6215 & 7.9723 \\
    \end{tabular}
    \end{ruledtabular}
\end{table}

\subsection{Lyapunov exponent}

For a circular orbit, Eq.~\eqref{eq:energy} gives $\dot{t}=E_c/f(r_c)$. Using Eq.~\eqref{eq:Ec} and $f(r_c)=(a r_c-2M)/r_c$, we obtain
\begin{equation}
\dot{t}^{2}=\frac{E_c^{2}}{f(r_c)^{2}}=\frac{r_c}{a r_c-3M}.
\end{equation}
Substituting this and Eq.~\eqref{eq:V2timelike} into Eq.~\eqref{eq:lyapunov}, the Lyapunov exponent of timelike circular geodesics is
\begin{equation}
\lambda^{2}=-\frac{V_{\mathrm{eff}}''(r_c)}{2\dot{t}^{2}}
=\frac{M\,(6M-a r_c)}{r_c^{4}}.
\label{eq:lambda_timelike}
\end{equation}
The behavior of this expression is as follows.
\begin{itemize}
    \item For $3M/a<r_c<6M/a$, $\lambda^{2}>0$ and $\lambda$ is real. The orbit is unstable, and small radial perturbations grow as $\delta r\propto e^{\lambda t}$.
    \item At $r_c=r_{\mathrm{ISCO}}=6M/a$, $\lambda=0$ and the orbit is marginally stable.
    \item For $r_c>6M/a$, $\lambda^{2}<0$ and $\lambda$ is imaginary. The orbit is stable, and small perturbations oscillate with the radial frequency
    \begin{equation}
    \omega_r^{2}=-\lambda^{2}=\frac{M\,(a r_c-6M)}{r_c^{4}},
    \end{equation}
    so that $\omega_r^{2}/\Omega^{2}=a-6M/r_c$.
\end{itemize}
Comparing with the Schwarzschild case $\lambda^{2}=M(6M-r_c)/r_c^{4}$, the monopole charge enters only through $a r_c$. The unstable region $3M/a<r_c<6M/a$ extends to larger radii as $\mu$ increases, while its width in units of $M/a$ remains $3$.

Approaching the photon sphere, $r_c\to 3M/a$, Eq.~\eqref{eq:lambda_timelike} gives
\begin{equation}
\lambda\to\frac{a^{2}}{3\sqrt{3}\,M},
\end{equation}
which coincides with the Lyapunov exponent of the null circular orbit (see the next section). This confirms that the timelike orbits merge continuously into the null orbit at the photon sphere.

\subsection{Effective potential and the role of the monopole charge}

\begin{figure*}[t]
    \centering
    \includegraphics[width=0.9\textwidth]{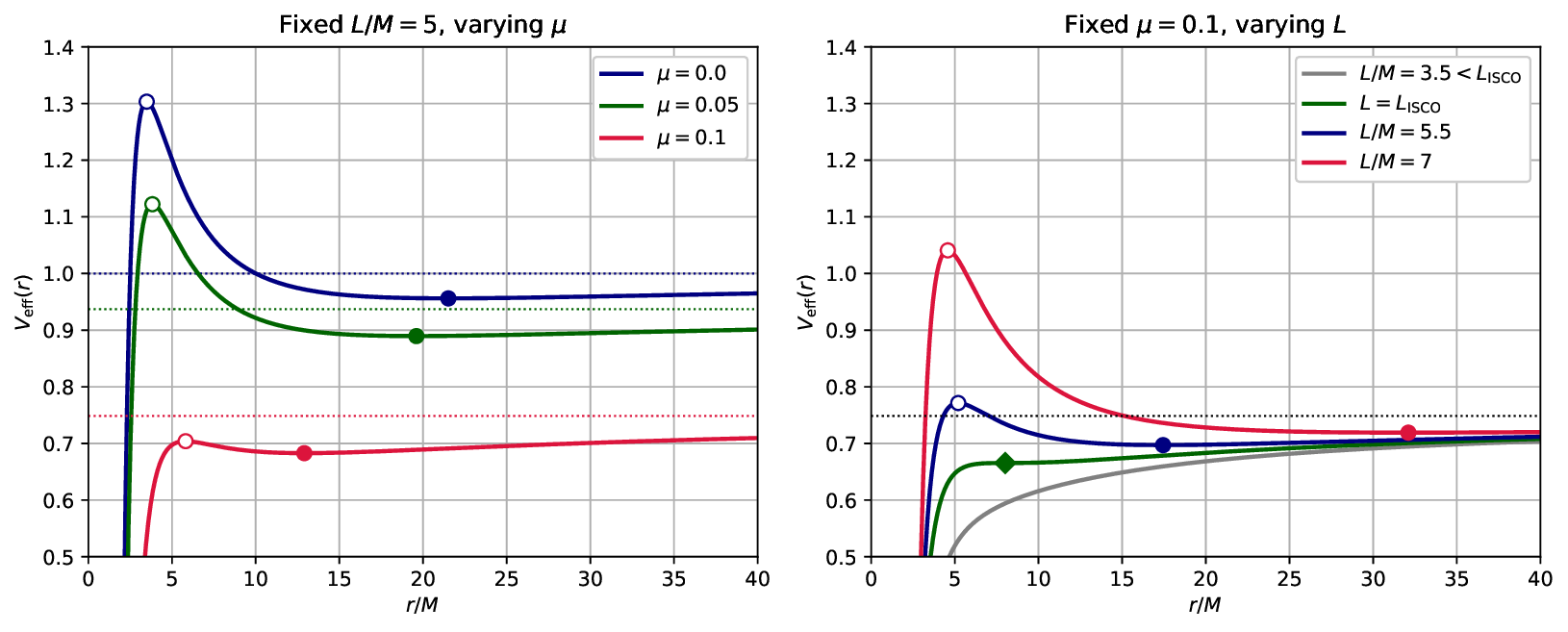}
    \caption{Effective potential $V_{\mathrm{eff}}(r)$ of timelike geodesics for $M=1$. \textit{Left panel:} fixed $L/M=5$ for different values of $\mu$. Dotted lines show the asymptotic value $1-8\pi\mu^{2}$. \textit{Right panel:} fixed $\mu=0.10$ for different values of $L$. Open and filled circles mark the unstable (maximum) and stable (minimum) circular orbits, respectively. The diamond marks the inflection point at the ISCO, which occurs for $L=L_{\mathrm{ISCO}}=2\sqrt{3}M/(1-8\pi\mu^{2})$.}
    \label{fig:Vtimelike}
\end{figure*}

Figure~\ref{fig:Vtimelike} shows the effective potential of Eq.~\eqref{eq:Vtimelike} for $M=1$. Circular orbits sit at the extrema of $V_{\mathrm{eff}}$. Equation~\eqref{eq:V1timelike} shows that these are the roots of $Mr^{2}-aL^{2}r+3ML^{2}=0$, namely
\begin{equation}
r_{\pm}=\frac{aL^{2}\pm\sqrt{a^{2}L^{4}-12M^{2}L^{2}}}{2M}.
\label{eq:rpm}
\end{equation}
The smaller root $r_{-}$ is a maximum of $V_{\mathrm{eff}}$ and corresponds to an unstable circular orbit. The larger root $r_{+}$ is a minimum and corresponds to a stable circular orbit. Both are real only if $L>L_{\mathrm{ISCO}}=2\sqrt{3}M/a$.

The left panel shows the effect of $\mu$ at fixed $L/M=5$. Each curve approaches its own asymptotic value $a=1-8\pi\mu^{2}$ (dotted lines), which decreases as $\mu$ increases, so the whole potential is shifted downward. The positions of the extrema also change. As $\mu$ grows, the unstable orbit moves outward, from $r_{-}\approx 3.5M$ at $\mu=0$ to $r_{-}\approx 5.8M$ at $\mu=0.10$. The stable orbit moves inward, from $r_{+}\approx 21.5M$ to $r_{+}\approx 12.9M$. The maximum and minimum therefore approach each other, and the potential well becomes shallower. This happens because $L_{\mathrm{ISCO}}=2\sqrt{3}M/a$ increases with $\mu$ (Table~\ref{tab:isco}), so a fixed value of $L$ lies closer to the critical value for larger $\mu$.

The right panel shows the effect of $L$ at fixed $\mu=0.10$, for which $L_{\mathrm{ISCO}}\approx 4.63M$ and $r_{\mathrm{ISCO}}\approx 8.01M$. The behavior is divided into three cases.
\begin{itemize}
    \item For $L<L_{\mathrm{ISCO}}$, the potential has no extrema and decreases monotonically towards the horizon. No circular orbits exist, and a particle that crosses the region is captured by the black hole.
    \item For $L=L_{\mathrm{ISCO}}$, the maximum and the minimum merge into an inflection point (diamond), at which $V_{\mathrm{eff}}'=V_{\mathrm{eff}}''=0$. This is the marginally stable orbit at $r_{\mathrm{ISCO}}=6M/a$.
    \item For $L>L_{\mathrm{ISCO}}$, a maximum and a minimum appear and move apart as $L$ increases. The minimum moves to larger radii, while the maximum moves inward towards the photon sphere $r_{\mathrm{ph}}=3M/a$.
\end{itemize}
These results are consistent with the Lyapunov analysis above. The unstable orbits ($\lambda^{2}>0$) lie at the maxima of $V_{\mathrm{eff}}$ with $r_c<6M/a$, and the stable orbits ($\lambda^{2}<0$) lie at the minima with $r_c>6M/a$. Overall, a larger monopole charge requires a larger angular momentum to sustain stable orbits and moves the region of stable circular motion outward.

In general relativity, the Schwarzschild black hole has the photon sphere at $r_{\mathrm{ph}}=3M$, the ISCO at $r_{\mathrm{ISCO}}=6M$, and the ISCO parameters $E_{\mathrm{ISCO}}=\sqrt{8/9}\approx0.943$ and $L_{\mathrm{ISCO}}=2\sqrt{3}M$. The Lyapunov exponent of the unstable circular null orbit is $\lambda=1/(3\sqrt{3}M)\approx0.192/M$. The global monopole charge modifies all of these quantities through the single parameter $a=1-8\pi\mu^{2}$. The radii and the angular momentum are rescaled by $1/a$, the ISCO energy by $\sqrt{a}$, and the photon-sphere Lyapunov exponent by $a^{2}$, which gives $\lambda=a^{2}/(3\sqrt{3}M)$. For $\mu=0.10$, for example, we find $r_{\mathrm{ph}}\approx4.01M$, $r_{\mathrm{ISCO}}\approx8.01M$ and $\lambda\approx0.108/M$. The monopole therefore pushes the region of stable circular orbits outward and reduces the instability rate of the unstable orbits, and all GR values are recovered for $\mu\to0$. Since the rescaling is the same for $r_{\mathrm{ph}}$ and $r_{\mathrm{ISCO}}$, their ratio stays fixed at $r_{\mathrm{ISCO}}/r_{\mathrm{ph}}=2$ as in GR. This is a special feature of the monopole, because in spacetimes where the correction enters differently, such as Schwarzschild--de Sitter, the photon sphere stays at $3M$ while the ISCO shifts, so the ratio changes. The same outward shift of the ISCO with the monopole parameter has been reported for global monopole black holes in other settings~\cite{fR_monopole,nonminimal_monopole}. The effect is opposite to that of an electric charge in the Reissner--Nordstr\"om solution, where increasing the charge moves the ISCO inward from $6M$ towards $4M$ in the extremal limit~\cite{Chandrasekhar:1983}. A positive cosmological constant introduces an outermost stable circular orbit in addition to the ISCO, so the stable region becomes a finite band, whereas for the monopole $V_{\mathrm{eff}}$ tends to the constant $a$ at infinity and stable orbits extend to arbitrarily large $r$. We also note that the spacetime is not asymptotically flat, so the coordinate time $t$ is normalized differently from the Schwarzschild case, and the values of $\lambda$, $E$ and $\Omega$ should be compared with the corresponding GR quantities with this in mind. Comparing quantities measured by a local observer, such as the ratio $\omega_r^{2}/\Omega^{2}=a-6M/r_c$ of the radial and orbital frequencies, avoids this ambiguity.

\section{Stability of null geodesics}
\label{sec:null}

For a null geodesic we set $\varepsilon=0$ in Eq.~\eqref{eq:effective}. Recalling that $a\equiv1-8\pi\mu^{2}$ and $f(r)=a-2M/r$, the effective potential is
\begin{equation}
V_{\mathrm{eff}}(r)=L^{2}\,\frac{f(r)}{r^{2}}=L^{2}\left(\frac{a}{r^{2}}-\frac{2M}{r^{3}}\right).
\label{eq:Vnull}
\end{equation}
Particle orbits in this spacetime were discussed in Ref.~\cite{Dadhich:1997}, and here we analyze the stability of the null orbits with the Lyapunov method of Ref.~\cite{Cardoso:2008bp}. The potential is proportional to $L^{2}$, so the radial equation can be written as
\begin{equation}
\dot r^{2}=L^{2}\left[\frac{1}{b^{2}}-\frac{f(r)}{r^{2}}\right],
\qquad b\equiv\frac{L}{E}.
\label{eq:nullradial}
\end{equation}
Changing $L$ rescales the potential without changing its shape or the position of its extrema. The physics therefore depends only on the impact parameter $b$, and we use $V_{\mathrm{eff}}/L^{2}=f(r)/r^{2}$ below. In terms of $u=1/r$, the orbit equation is
\begin{equation}
\left(\frac{du}{d\phi}\right)^{2}=\frac{1}{b^{2}}-a\,u^{2}+2Mu^{3},
\qquad
\frac{d^{2}u}{d\phi^{2}}=-a\,u+3Mu^{2}.
\label{eq:nullorbit}
\end{equation}

\subsection{Photon sphere and critical impact parameter}

The first derivative of Eq.~\eqref{eq:Vnull} is
\begin{equation}
V_{\mathrm{eff}}'(r)=-\frac{2L^{2}\,(a r-3M)}{r^{4}}.
\end{equation}
It vanishes at a single radius, the photon sphere,
\begin{equation}
r_{\mathrm{ph}}=\frac{3M}{1-8\pi\mu^{2}}=\frac{3M}{a}.
\label{eq:rph}
\end{equation}
Since $r_h=2M/a$, we have $r_{\mathrm{ph}}/r_h=3/2$ for every $\mu$, the same ratio as in general relativity. At $r_{\mathrm{ph}}$ we find $f(r_{\mathrm{ph}})=a/3$, so $E^{2}/L^{2}=a^{3}/(27M^{2})$ and the critical impact parameter is
\begin{equation}
b_c=\frac{L}{E}\bigg|_{r_{\mathrm{ph}}}=\frac{r_{\mathrm{ph}}}{\sqrt{f(r_{\mathrm{ph}})}}=\frac{3\sqrt{3}\,M}{(1-8\pi\mu^{2})^{3/2}}.
\label{eq:bc}
\end{equation}
Both $r_{\mathrm{ph}}$ and $b_c$ increase with $\mu$, and they reduce to $3M$ and $3\sqrt{3}M$ for $\mu=0$. The second derivative is
\begin{equation}
V_{\mathrm{eff}}''(r)=\frac{6L^{2}(a r-4M)}{r^{5}}
\quad\Rightarrow\quad
V_{\mathrm{eff}}''(r_{\mathrm{ph}})=-\frac{2a^{5}L^{2}}{81M^{4}}<0 .
\end{equation}
The photon sphere is therefore a maximum of the potential, and the null circular orbit is unstable for every allowed value of $\mu$. Because $V_{\mathrm{eff}}'$ has no other zero outside the horizon, the potential has no minimum, and unlike the timelike case no stable null circular orbit exists. The impact parameter then divides the photon trajectories into three classes: photons with $b<b_c$ are captured by the black hole, photons with $b>b_c$ are scattered back to large radii, and photons with $b=b_c$ approach the unstable circular orbit asymptotically.

\subsection{Lyapunov exponent}

Following Ref.~\cite{Cardoso:2008bp}, the Lyapunov exponent of a circular orbit is given by Eq.~\eqref{eq:lyapunov}. For the circular null orbit, Eq.~\eqref{eq:energy} gives $\dot t=E/f(r_{\mathrm{ph}})=3E/a$, so that $\dot t^{2}=9E^{2}/a^{2}=aL^{2}/(3M^{2})$. Substituting this and $V_{\mathrm{eff}}''(r_{\mathrm{ph}})$ into Eq.~\eqref{eq:lyapunov}, we obtain
\begin{equation}
\lambda^{2}=-\frac{V_{\mathrm{eff}}''(r_{\mathrm{ph}})}{2\dot t^{2}}=\frac{a^{4}}{27M^{2}},
\qquad
\lambda=\frac{(1-8\pi\mu^{2})^{2}}{3\sqrt{3}\,M}.
\label{eq:lambda_null}
\end{equation}
Since $\lambda$ is real and positive, small perturbations of the circular photon orbit grow as $e^{\lambda t}$, and the instability time scale $1/\lambda=3\sqrt{3}M/a^{2}$ grows with $\mu$. The same result follows from the general expression $\lambda^{2}=f_c(2f_c-r_c^{2}f_c'')/(2r_c^{2})$ evaluated at $r_c=r_{\mathrm{ph}}$. The orbital angular velocity of the photon sphere is
\begin{equation}
\Omega_c=\frac{\dot\phi}{\dot t}\bigg|_{r_{\mathrm{ph}}}=\frac{1}{b_c}=\frac{a^{3/2}}{3\sqrt{3}\,M},
\end{equation}
so that
\begin{equation}
\frac{\lambda}{\Omega_c}=\sqrt{1-8\pi\mu^{2}}.
\label{eq:ratio}
\end{equation}
In the Schwarzschild case $\lambda=\Omega_c$, and the monopole charge breaks this equality. The timelike result of Sec.~\ref{sec:timelike} approaches Eq.~\eqref{eq:lambda_null} as $r_c\to r_{\mathrm{ph}}$, so the two families of orbits join continuously at the photon sphere. Table~\ref{tab:null} lists the null circular orbit parameters for several values of $\mu$.

\begin{table}[t]
    \caption{Photon sphere parameters for $M=1$. The Lyapunov exponent $\lambda$ and angular velocity $\Omega_c$ are defined with respect to the coordinate time $t$.}
    \label{tab:null}
    \begin{ruledtabular}
    \begin{tabular}{cccccc}
        $\mu$ & $a$ & $r_{\mathrm{ph}}/M$ & $b_c/M$ & $\Omega_c M$ & $\lambda M$ \\
        \hline
        0.00 & 1.0000 & 3.0000  & 5.1962  & 0.1925 & 0.1925 \\
        0.05 & 0.9372 & 3.2011  & 5.7274  & 0.1746 & 0.1690 \\
        0.10 & 0.7487 & 4.0071  & 8.0213  & 0.1247 & 0.1079 \\
        0.15 & 0.4345 & 6.9043  & 18.141  & 0.0551 & 0.0363 \\
        0.18 & 0.1857 & 16.155  & 64.935  & 0.0154 & 0.0066 \\
    \end{tabular}
    \end{ruledtabular}
\end{table}

\subsection{Effective potential and photon trajectories}

\begin{figure*}[t]
    \centering
    \includegraphics[width=0.9\textwidth]{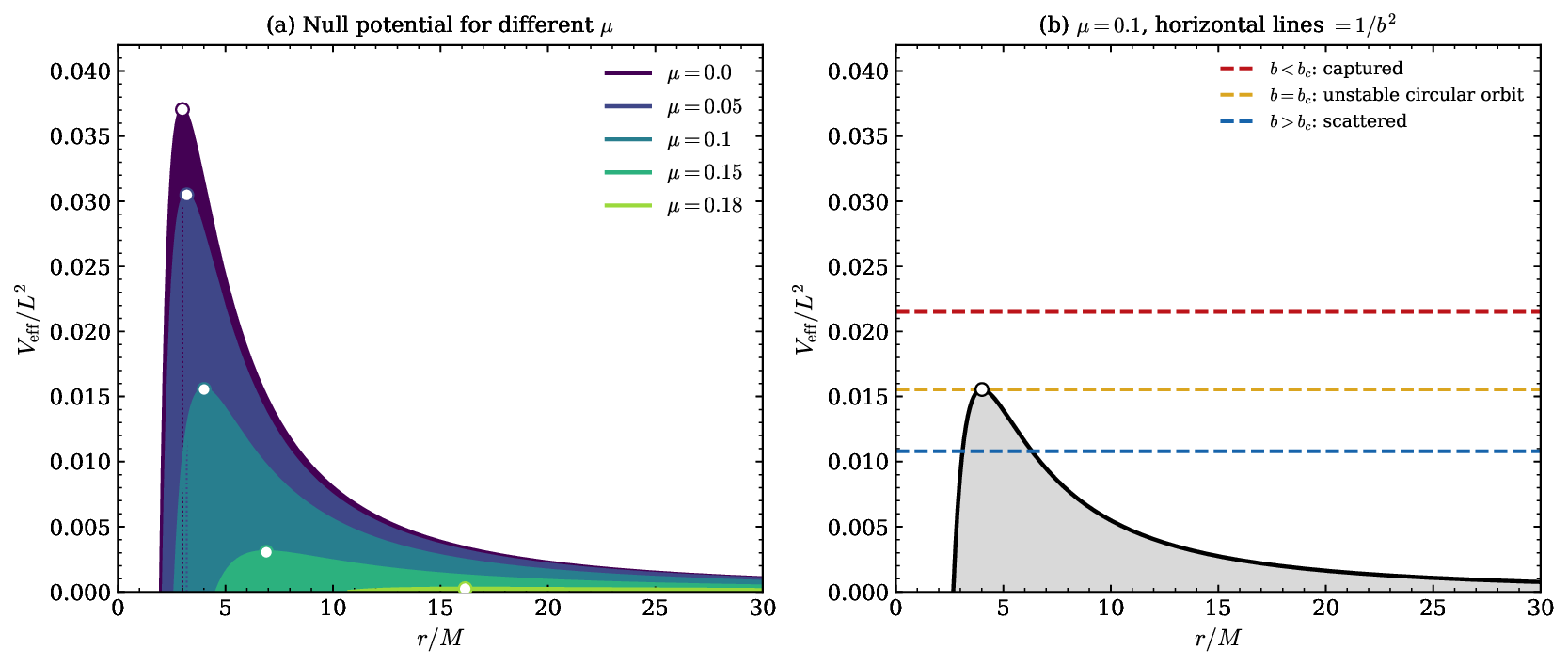}
    \caption{Effective potential $V_{\mathrm{eff}}/L^{2}=f(r)/r^{2}$ of null geodesics for $M=1$. \textit{Left panel:} different values of $\mu$. Open circles mark the maximum at the photon sphere $r_{\mathrm{ph}}=3M/(1-8\pi\mu^{2})$. \textit{Right panel:} fixed $\mu=0.10$. The dashed horizontal lines show $E^{2}/L^{2}=1/b^{2}$ for impact parameters below, equal to, and above the critical value $b_c=3\sqrt{3}M/(1-8\pi\mu^{2})^{3/2}$.}
    \label{fig:Vnull}
\end{figure*}

Figure~\ref{fig:Vnull} shows the potential $V_{\mathrm{eff}}/L^{2}=f(r)/r^{2}$. In the left panel, each curve has a single maximum at $r_{\mathrm{ph}}$ with height $a^{3}/(27M^{2})$, and the potential tends to zero at infinity for every $\mu$. As $\mu$ increases, the maximum moves outward and becomes lower, which is consistent with Eqs.~\eqref{eq:rph} and \eqref{eq:bc}. For $\mu=0.15$ the peak is already about a twelfth of the Schwarzschild value. In the right panel, for $\mu=0.10$ and $b_c\approx8.02M$, the horizontal lines show $E^{2}/L^{2}=1/b^{2}$. A line above the peak ($b<b_c$) corresponds to capture, a line touching the peak ($b=b_c$) corresponds to the unstable circular orbit, and a line below the peak ($b>b_c$) corresponds to scattering.

\begin{figure*}[t]
    \centering
    \includegraphics[width=0.9\textwidth]{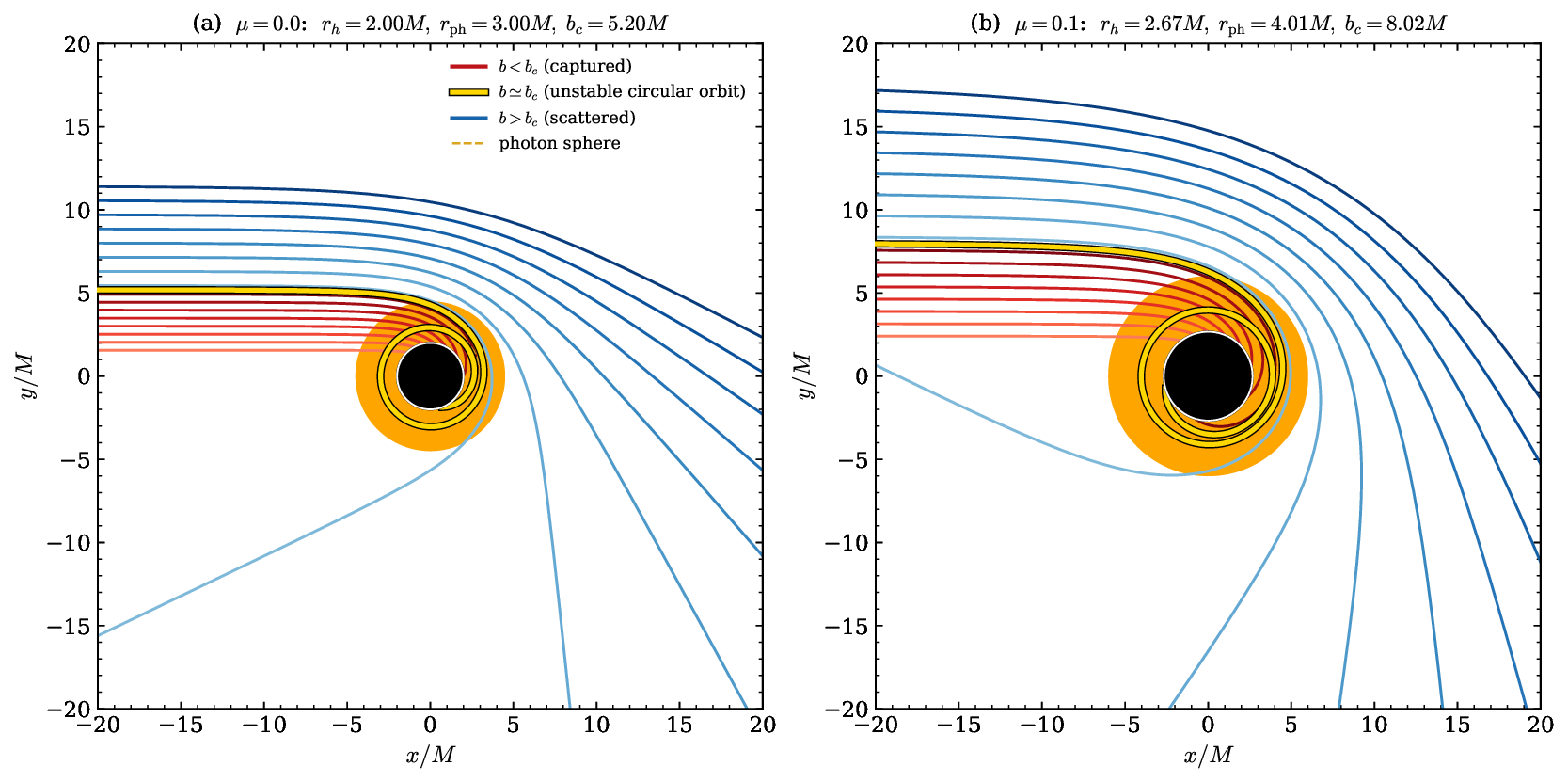}
    \caption{Null geodesics in the equatorial plane for $M=1$ in general relativity ($\mu=0$, left) and for $\mu=0.10$ (right). The black disc is the event horizon and the dashed circle is the photon sphere $r_{\mathrm{ph}}=3M/(1-8\pi\mu^{2})$. Red curves ($b<b_c$) are captured, blue curves ($b>b_c$) are scattered to large radii, and the gold curve ($b\simeq b_c$) winds around the unstable circular photon orbit. The critical impact parameter is $b_c=3\sqrt{3}M/(1-8\pi\mu^{2})^{3/2}$.}
    \label{fig:nullorbits}
\end{figure*}

Figure~\ref{fig:nullorbits} shows the corresponding trajectories, obtained by integrating Eq.~\eqref{eq:nullorbit} for a beam of photons incident from the left, for $\mu=0$ and $\mu=0.10$. In both panels, rays with $b<b_c$ (red) cross the photon sphere and fall into the horizon. Rays with $b>b_c$ (blue) reach a minimum radius outside the photon sphere and escape. The ray with $b\simeq b_c$ (gold) winds around the photon sphere before leaving or falling in, which is the signature of the unstable circular orbit. For $\mu=0.10$ the horizon ($r_h\approx2.67M$), the photon sphere ($r_{\mathrm{ph}}\approx4.01M$) and the capture region ($b_c\approx8.02M$) are all larger than in the Schwarzschild case ($2M$, $3M$ and $5.20M$), so the black hole captures photons from a wider range of impact parameters. Because $f(\infty)=a\neq1$, the beam is only approximately parallel at large distances, and the launch angle is fixed by $b$ through Eq.~\eqref{eq:nullradial}.

The scalings in Eqs.~\eqref{eq:rph}, \eqref{eq:bc} and \eqref{eq:lambda_null} have a simple origin. With the rescalings $\hat t=\sqrt{a}\,t$ and $\rho=r/\sqrt{a}$, the metric of Eq.~\eqref{eq:metric} becomes
\begin{eqnarray}
ds^{2}=-\left(1-\frac{2\hat M}{\rho}\right)d\hat t^{2}+\frac{d\rho^{2}}{1-2\hat M/\rho}+a\,\rho^{2}d\Omega^{2}, 
\end{eqnarray}
\begin{equation}
    \hat M=\frac{M}{a^{3/2}} \nonumber,
\end{equation}
which is the Schwarzschild metric of mass $\hat M$ with a solid-angle deficit~\cite{Barriola:1989hx}, since the angular part is multiplied by $a$. In the $(\hat t,\rho)$ variables the photon sphere is at $3\hat M$, and the critical impact parameter is $3\sqrt{3}\hat M$, which reproduces Eq.~\eqref{eq:bc}. The Lyapunov exponent with respect to $\hat t$ is $1/(3\sqrt{3}\hat M)$, and converting to $t$ gives an additional factor $\sqrt{a}$, so that $\lambda=\sqrt{a}\,a^{3/2}/(3\sqrt{3}M)=a^{2}/(3\sqrt{3}M)$, in agreement with Eq.~\eqref{eq:lambda_null}. This provides an independent check of our results.

In general relativity (Schwarzschild), $r_{\mathrm{ph}}=3M$, $b_c=3\sqrt{3}M$ and $\lambda=\Omega_c=1/(3\sqrt{3}M)\approx0.192/M$. In the global monopole spacetime~\cite{Barriola:1989hx,Dadhich:1997}, $r_{\mathrm{ph}}$ is enlarged by $1/a$, $b_c$ by $1/a^{3/2}$, and $\lambda$ and $\Omega_c$ are reduced by $a^{2}$ and $a^{3/2}$, respectively. For $\mu=0.10$, the instability rate is reduced by $44\%$ ($\lambda M\approx0.108$), so photons spend a longer time near the unstable orbit.

Table~\ref{tab:comparison} compares these quantities with other static spherically symmetric black holes with $f(r)$ of closed form. For a metric $-f\,dt^{2}+dr^{2}/f+r^{2}d\Omega^{2}$, the photon-sphere condition gives the general relation $\lambda^{2}/\Omega_c^{2}=f_c-r_c^{2}f_c''/2$, which we use for the last column. The cases are as follows.
\begin{itemize}
    \item \textit{Reissner--Nordstr\"om} ($f=1-2M/r+Q^{2}/r^{2}$). The charge moves the photon sphere inward from $3M$ towards $2M$ at extremality, the opposite trend to the monopole, and $\lambda/\Omega_c=\sqrt{1-2Q^{2}/r_{\mathrm{ph}}^{2}}<1$.
    \item \textit{Schwarzschild--de Sitter} ($f=1-2M/r-\Lambda r^{2}/3$). The photon sphere stays at $3M$, while $b_c=3\sqrt{3}M/\sqrt{1-9\Lambda M^{2}}$ increases and $\lambda=\sqrt{1/(27M^{2})-\Lambda/3}$ decreases with $\Lambda$, which follows from the general expression for $\lambda$ above. Here $\lambda=\Omega_c$ as in GR.
    \item \textit{Schwarzschild-like black hole in bumblebee gravity}~\cite{Casana:2018}. The metric $-(1-2M/r)dt^{2}+(1+\ell)dr^{2}/(1-2M/r)+r^{2}d\Omega^{2}$ has the same photon sphere and $b_c$ as GR, but $\dot r^{2}$ in Eq.~\eqref{eq:nullradial} acquires a factor $1/(1+\ell)$, which gives $\lambda=\Omega_c/\sqrt{1+\ell}$.
\end{itemize}
The global monopole therefore differs from these cases in that it shifts $r_{\mathrm{ph}}$ and $b_c$ together while keeping $r_{\mathrm{ph}}/r_h=3/2$ fixed. The Reissner--Nordstr\"om and de Sitter cases change this ratio or leave $r_{\mathrm{ph}}$ unchanged. The monopole also lowers $\lambda$, as the cosmological constant does, but through a spacetime that is not asymptotically flat. Global monopoles have also been studied in $f(R)$ gravity~\cite{fR_monopole} and with a nonminimal coupling to gravity~\cite{Nucamendi:2000,nonminimal_monopole}, where the metric function differs from Eq.~\eqref{eq:f}, so a direct comparison of the photon sphere requires the corresponding metric functions. In the bumblebee black holes with a global monopole studied in Ref.~\cite{Malik:2023}, the oscillation frequency and damping rate of quasinormal modes are reported to decrease as the monopole parameter grows, which is the same trend as our $\Omega_c$ and $\lambda$.

\begin{table*}[t]
    \caption{Photon sphere properties of static black holes. The monopole parameters enter through $a=1-8\pi\mu^{2}$, and $r_{\mathrm{ph}}$ for Reissner--Nordstr\"om is $\left[3M+\sqrt{9M^{2}-8Q^{2}}\right]/2$.}
    \label{tab:comparison}
    \begin{ruledtabular}
    \begin{tabular}{lccc}
        Black hole & $r_{\mathrm{ph}}$ & $b_c$ & $\lambda/\Omega_c$ \\
        \hline
        Schwarzschild (GR) & $3M$ & $3\sqrt{3}M$ & $1$ \\
        Reissner--Nordstr\"om & $\dfrac{3M+\sqrt{9M^{2}-8Q^{2}}}{2}$ & $\dfrac{r_{\mathrm{ph}}^{2}}{\sqrt{r_{\mathrm{ph}}^{2}-2Mr_{\mathrm{ph}}+Q^{2}}}$ & $\sqrt{1-\dfrac{2Q^{2}}{r_{\mathrm{ph}}^{2}}}$ \\
        Schwarzschild--de Sitter & $3M$ & $\dfrac{3\sqrt{3}M}{\sqrt{1-9\Lambda M^{2}}}$ & $1$ \\
        Bumblebee (Schwarzschild-like)~\cite{Casana:2018} & $3M$ & $3\sqrt{3}M$ & $\dfrac{1}{\sqrt{1+\ell}}$ \\
        Global monopole (this work) & $\dfrac{3M}{a}$ & $\dfrac{3\sqrt{3}M}{a^{3/2}}$ & $\sqrt{a}$ \\
    \end{tabular}
    \end{ruledtabular}
\end{table*}

In asymptotically flat spacetimes, $\Omega_c$ and $\lambda$ of the circular photon orbit determine the eikonal quasinormal frequencies of test fields~\cite{Cardoso:2008bp}. Since the monopole metric is not asymptotically flat, we test this relation directly in Sec.~\ref{sec:qnm}.

\section{Black hole shadow and constraints from EHT observations}
\label{sec:shadow}

\subsection{Shadow of a static observer}

Photons with $b<b_c$ are captured by the black hole, so a distant observer sees a dark region on the sky bounded by the photons with $b=b_c$. Because the spacetime is not asymptotically flat, we define the angular size with respect to a static observer at radius $r_o>r_{\mathrm{ph}}$, with the orthonormal tetrad $e_{\hat t}=f^{-1/2}\partial_t$, $e_{\hat r}=f^{1/2}\partial_r$, $e_{\hat\phi}=r^{-1}\partial_\phi$. A photon with conserved $E$ and $L$ has the local momentum components $p^{\hat t}=E/\sqrt{f(r_o)}$ and $p^{\hat\phi}=L/r_o$, so the angle $\alpha$ between its direction and the radial direction pointing towards the black hole satisfies
\begin{equation}
\sin\alpha=\frac{p^{\hat\phi}}{p^{\hat t}}=\frac{b\sqrt{f(r_o)}}{r_o}.
\end{equation}
The edge of the shadow corresponds to $b=b_c$, which gives
\begin{equation}
\sin\alpha_{\mathrm{sh}}=\frac{b_c\sqrt{f(r_o)}}{r_o}
=\frac{3\sqrt{3}\,M}{a^{3/2}\,r_o}\sqrt{a-\frac{2M}{r_o}}.
\label{eq:alpha_sh}
\end{equation}
For $r_o\gg M$, which is the case for astrophysical observers, $f(r_o)\to a$ and
\begin{equation}
\alpha_{\mathrm{sh}}\simeq\frac{3\sqrt{3}\,M}{a\,r_o}\left(1+\mathcal{O}\!\left(\frac{M}{r_o}\right)\right).
\label{eq:alpha_sh_far}
\end{equation}
The shadow radius, $R_{\mathrm{sh}}\equiv r_o\,\alpha_{\mathrm{sh}}$, is therefore
\begin{equation}
R_{\mathrm{sh}}=\frac{3\sqrt{3}\,M}{1-8\pi\mu^{2}},
\qquad
\frac{R_{\mathrm{sh}}}{R_{\mathrm{sh}}^{\mathrm{Schw}}}=\frac{1}{1-8\pi\mu^{2}},
\label{eq:Rsh}
\end{equation}
where $R_{\mathrm{sh}}^{\mathrm{Schw}}=3\sqrt{3}M$. Note that $R_{\mathrm{sh}}=b_c\sqrt{a}$, so the shadow is not simply $b_c$, and the factor $\sqrt{f(\infty)}=\sqrt{a}$ is the effect of the non-asymptotically-flat normalization of the observer's proper time. In the language of the Schwarzschild mapping of Sec.~\ref{sec:null}, this is $3\sqrt{3}\hat M\sqrt{a}$. The ratio $R_{\mathrm{sh}}/r_{\mathrm{ph}}=\sqrt{3}$ is the same as in general relativity. For the angular diameter we obtain
\begin{equation}
\theta_{\mathrm{sh}}=2\alpha_{\mathrm{sh}}\simeq\frac{6\sqrt{3}\,M}{a\,r_o}.
\end{equation}
Table~\ref{tab:shadow} lists the shadow radius for several values of $\mu$, together with the Schwarzschild shadow deviation parameter \cite{Psaltis:2020}
\begin{equation}
\delta\equiv\frac{R_{\mathrm{sh}}}{3\sqrt{3}M}-1=\frac{1}{1-8\pi\mu^{2}}-1=\frac{8\pi\mu^{2}}{1-8\pi\mu^{2}},
\label{eq:delta}
\end{equation}
which is used by the EHT collaboration. The monopole charge always enlarges the shadow, so $\delta\geq0$, and $\delta\to\infty$ as $\mu\to1/\sqrt{8\pi}$.

\begin{table}[t]
    \caption{Shadow radius of the black hole for a distant static observer, for $M=1$.}
    \label{tab:shadow}
    \begin{ruledtabular}
    \begin{tabular}{ccccc}
        $\mu$ & $a$ & $R_{\mathrm{sh}}/M$ & $2R_{\mathrm{sh}}/M$ & $\delta$ \\
        \hline
        0.00 & 1.0000 & 5.1962  & 10.392 & 0.000 \\
        0.05 & 0.9372 & 5.5446  & 11.089 & 0.067 \\
        0.10 & 0.7487 & 6.9405  & 13.881 & 0.336 \\
        0.15 & 0.4345 & 11.959  & 23.917 & 1.301 \\
        0.18 & 0.1857 & 27.982  & 55.963 & 4.385 \\
    \end{tabular}
    \end{ruledtabular}
\end{table}

\subsection{Photon ring}

The Lyapunov exponent controls the structure of the photon ring, the sequence of images formed by photons that make several half-orbits around the unstable circular orbit before reaching the observer~\cite{Gralla:2019}. Each additional half-orbit takes the coordinate time $\pi/\Omega_c$, during which the separation of neighboring rays grows by $e^{\lambda\pi/\Omega_c}$, so that successive sub-images are demagnified by the factor $e^{-\gamma}$ with
\begin{equation}
\gamma=\frac{\pi\lambda}{\Omega_c}=\pi\sqrt{1-8\pi\mu^{2}},
\label{eq:gamma}
\end{equation}
where we used Eq.~\eqref{eq:ratio}. This depends only on the ratio $\lambda/\Omega_c$, which is independent of the normalization of $t$. In the Schwarzschild case $\gamma=\pi$ and the demagnification is $e^{-\pi}\approx0.043$, while for $\mu=0.10$ we obtain $e^{-\gamma}\approx0.066$. The photon ring of the monopole black hole is therefore less strongly demagnified than in general relativity, and this ratio is a signature that is independent of the overall shadow size.

\subsection{Constraints from EHT observations of M87* and Sgr A*}

The EHT collaboration expresses the ring size of M87*~\cite{EHT:M87VI} and Sgr A*~\cite{EHT:SgrAVI} through the deviation $\delta$ of the inferred shadow diameter from the Schwarzschild value $6\sqrt{3}\,\theta_g$, where $\theta_g=GM/(Dc^{2})$ is fixed by prior knowledge of the mass-to-distance ratio. We use the following published values.
\begin{itemize}
    \item \textit{Sgr A*.} The ring diameter is $51.8\pm2.3\,\mu$as. With the VLTI prior ($\theta_g=5.125\,\mu$as, $M=4.297\times10^{6}M_\odot$, $D=8.277$ kpc), $\delta=-0.08\pm0.09$. With the Keck prior ($\theta_g=4.92\,\mu$as), $\delta=-0.04^{+0.09}_{-0.10}$.
    \item \textit{M87*.} The ring diameter is $42\pm3\,\mu$as, with $M=(6.5\pm0.7)\times10^{9}M_\odot$, $D=16.8$ Mpc and $\theta_g=3.8\pm0.4\,\mu$as. With the stellar-dynamical mass prior, $\delta=-0.01\pm0.17$.
\end{itemize}
For a black hole with a given $\theta_g$ the predicted deviation is Eq.~\eqref{eq:delta}, so for the monopole black hole the angular shadow diameter is
\begin{equation}
\theta_{\mathrm{sh}}=\frac{6\sqrt{3}\,\theta_g}{1-8\pi\mu^{2}} .
\end{equation}
For Sgr A* with the VLTI prior this gives $\theta_{\mathrm{sh}}\approx53.3\,\mu$as for $\mu=0$, $56.8\,\mu$as for $\mu=0.05$ and $71.1\,\mu$as for $\mu=0.10$. For M87*, it gives $39.5$, $42.1$ and $52.7\,\mu$as, respectively.

Since $\delta\geq0$ for every $\mu$, we compare Eq.~\eqref{eq:delta} with the part of the EHT posterior at $\delta\geq0$. Approximating each posterior as a Gaussian with the quoted mean and (symmetrized) standard deviation, truncated at $\delta=0$, we obtain the one-sided $95\%$ upper limit $\delta_{95}$ in Table~\ref{tab:EHT}. Inverting Eq.~\eqref{eq:delta},
\begin{equation}
\mu\leq\mu_{\max}=\sqrt{\frac{\delta_{95}}{8\pi\,(1+\delta_{95})}},
\qquad
a\geq\frac{1}{1+\delta_{95}} .
\label{eq:mubound}
\end{equation}

\begin{table}[t]
    \caption{One-sided $95\%$ upper limits on the monopole parameter from the EHT shadow deviation $\delta$. The quoted $\delta_{95}$ follows from a Gaussian posterior truncated at $\delta\geq0$ (see text).}
    \label{tab:EHT}
    \begin{ruledtabular}
    \begin{tabular}{lcccc}
        Source & $\delta_{\mathrm{EHT}}$ & $\delta_{95}$ & $a_{\min}$ & $\mu_{\max}$ \\
        \hline
        Sgr A* (VLTI) & $-0.08\pm0.09$ & 0.132 & 0.883 & 0.068 \\
        Sgr A* (Keck) & $-0.04^{+0.09}_{-0.10}$ & 0.162 & 0.861 & 0.074 \\
        M87* & $-0.01\pm0.17$ & 0.327 & 0.754 & 0.099 \\
    \end{tabular}
    \end{ruledtabular}
\end{table}

\begin{figure*}[t]
    \centering
    \includegraphics[width=0.9\textwidth]{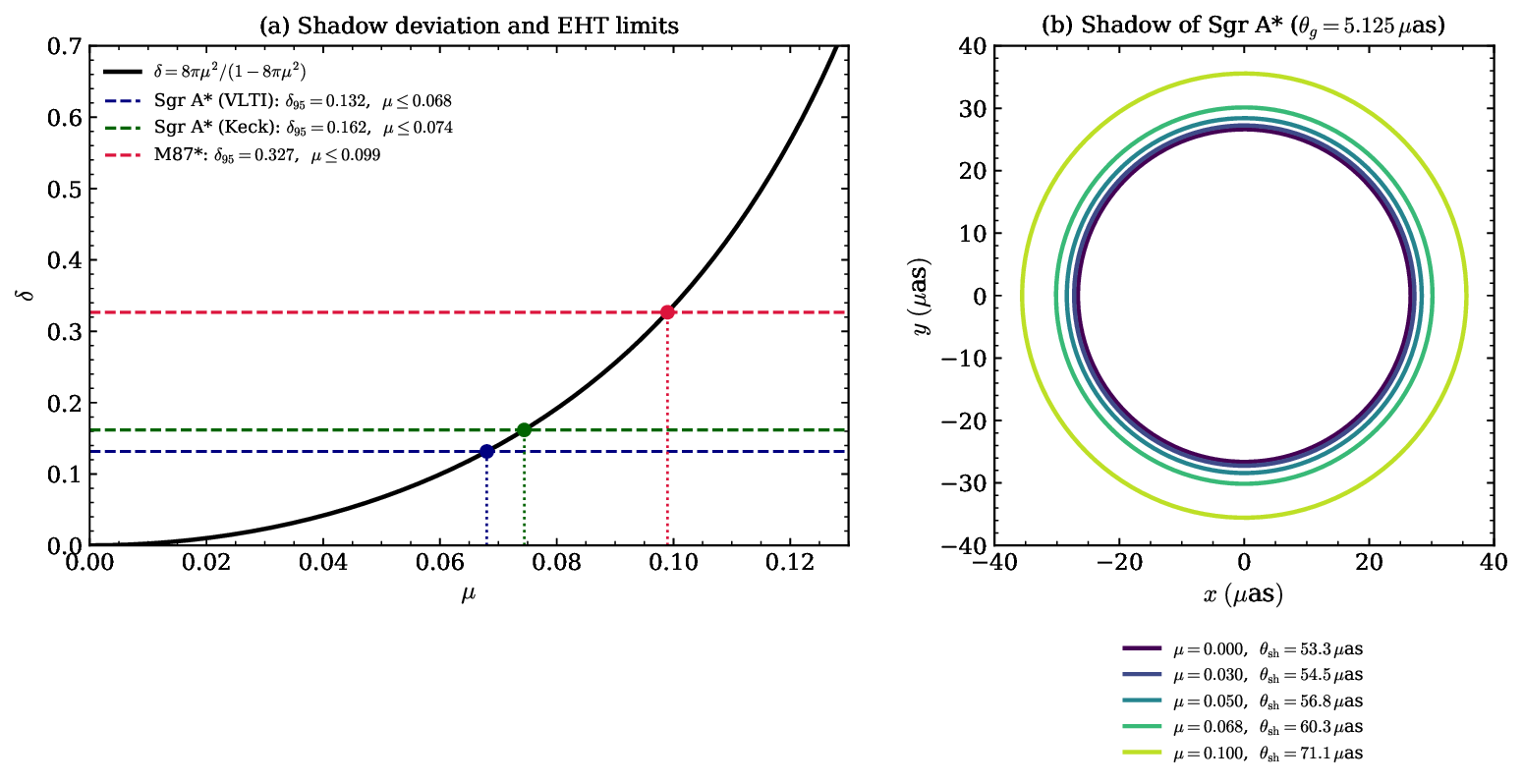}
    \caption{\textit{Left panel:} the shadow deviation $\delta=8\pi\mu^{2}/(1-8\pi\mu^{2})$ of the monopole black hole as a function of $\mu$. Horizontal dashed lines show the one-sided $95\%$ upper limits from the EHT observations of Sgr A* (VLTI and Keck priors) and M87*, and the dotted vertical lines show the corresponding bounds on $\mu$. \textit{Right panel:} angular radius of the shadow of Sgr A* (VLTI prior, $\theta_g=5.125\,\mu$as) for several values of $\mu$.}
    \label{fig:shadow}
\end{figure*}

The strongest bound comes from Sgr A* with the VLTI prior, $\mu\lesssim0.068$, which corresponds to $8\pi\mu^{2}\lesssim0.117$. Figure~\ref{fig:shadow} shows the predicted deviation as a function of $\mu$ together with these limits, and the shadow sizes on the sky for Sgr A*. The bound from M87* is weaker because of the larger uncertainty in $\delta$. We stress the following limitations.
\begin{itemize}
    \item The identification of the parameter $M$ with the mass inferred from stellar or gas dynamics is not unique in a spacetime that is not asymptotically flat, since Keplerian motion at large distance is modified by the factor $a$ in $f(\infty)$ and by the solid-angle deficit. We assume that $M$ is the dynamical mass, as is done for other non-flat solutions, and the limits in Table~\ref{tab:EHT} hold under this assumption.
    \item Because the metric is Schwarzschild with a rescaled mass $\hat M=M/a^{3/2}$ up to a solid-angle deficit, the shadow size alone cannot distinguish $\mu$ from a shift of the mass. The bound comes entirely from the independent mass-to-distance prior.
    \item The limits use the EHT calibration between ring and shadow diameter for Kerr-like and non-Kerr models, and neglect the spin of the black holes.
\end{itemize}
Hence Table~\ref{tab:EHT} should be read as an estimate of the allowed range of $\mu$, and a full analysis would need to repeat the EHT calibration for this spacetime.

\section{Quasinormal modes}
\label{sec:qnm}

Following Ref.~\cite{Cardoso:2008bp}, the unstable photon sphere found in Sec.~\ref{sec:null} is expected to control the eikonal quasinormal modes (QNMs) of the black hole. Since the monopole metric is not asymptotically flat, we test this expectation directly for a massless test scalar field $\Phi=r^{-1}\psi(r)\,Y_{\ell m}\,e^{-i\omega t}$, which obeys $\Box\Phi=0$ and leads to
\begin{equation}
\frac{d^{2}\psi}{dr_*^{2}}+\left[\omega^{2}-V(r)\right]\psi=0,
\qquad
V(r)=f(r)\left[\frac{\ell(\ell+1)}{r^{2}}+\frac{2M}{r^{3}}\right],
\label{eq:qnmV}
\end{equation}
with $dr_*=dr/f$. The potential vanishes at the horizon and decays as $1/r_*^{2}$ at large $r$, so we impose the usual boundary conditions of purely ingoing waves at the horizon and purely outgoing waves at infinity~\cite{Konoplya:2011}. All frequencies are defined with respect to the time $t$ of Eq.~\eqref{eq:metric}.

\subsection{Exact map to the Schwarzschild spectrum}

With the rescalings $\rho=r/\sqrt{a}$ and $\hat M=M/a^{3/2}$ used in Sec.~\ref{sec:null}, we have $f=a\,(1-2\hat M/\rho)$ and $r_*=\rho_*/\sqrt{a}$, and Eq.~\eqref{eq:qnmV} becomes
\begin{equation}
\frac{d^{2}\psi}{d\rho_*^{2}}+\left[\frac{\omega^{2}}{a}-\left(1-\frac{2\hat M}{\rho}\right)\left(\frac{\ell(\ell+1)/a}{\rho^{2}}+\frac{2\hat M}{\rho^{3}}\right)\right]\psi=0 .
\end{equation}
This is the Schwarzschild scalar equation for the mass $\hat M$ with $\ell(\ell+1)$ replaced by $\ell(\ell+1)/a$. Hence
\begin{equation}
\omega M=a^{2}\,\omega_{\mathrm{S}}(\ell_{\mathrm{eff}}),
\qquad
\ell_{\mathrm{eff}}(\ell_{\mathrm{eff}}+1)=\frac{\ell(\ell+1)}{a},
\label{eq:qnmmap}
\end{equation}
where $\omega_{\mathrm{S}}(\ell_{\mathrm{eff}})$ is the dimensionless Schwarzschild frequency ($M=1$) at the non-integer multipole $\ell_{\mathrm{eff}}$. For $\ell=0$ we have $\ell_{\mathrm{eff}}=0$ for every $\mu$, so the spectrum is exactly that of Schwarzschild rescaled by $a^{2}$. For the fundamental mode $\omega_{\mathrm{S}}\simeq0.1105-0.1049\,i$~\cite{Konoplya:2011}, this gives $\omega M\simeq a^{2}(0.1105-0.1049\,i)$. The frequency measured by a static observer at large distance is $\omega/\sqrt{a}$, so the black hole rings like a Schwarzschild black hole of mass $\hat M$, apart from the shift of $\ell$ to $\ell_{\mathrm{eff}}$. Equation~\eqref{eq:qnmmap} can be evaluated with any Schwarzschild method, and we use the third-order WKB approach~\cite{Iyer:1987} (higher orders are given in Ref.~\cite{Konoplya:2003}) and Leaver's continued fraction~\cite{Leaver:1985} for a numerical check.

\subsection{Eikonal limit and the photon sphere}

Since $\ell_{\mathrm{eff}}+\tfrac12=\sqrt{(\ell+\tfrac12)^{2}/a-(1-a)/(4a)}$, we have $\ell_{\mathrm{eff}}+\tfrac12\to(\ell+\tfrac12)/\sqrt{a}$ for $\ell\gg1$. Using the Schwarzschild eikonal result $\omega_{\mathrm{S}}\simeq[(\ell_{\mathrm{eff}}+\tfrac12)-i(n+\tfrac12)]/(3\sqrt{3})$ in Eq.~\eqref{eq:qnmmap}, we obtain
\begin{eqnarray}
\omega M &\simeq& (\ell+\tfrac12)\,\frac{a^{3/2}}{3\sqrt{3}}
-i\,(n+\tfrac12)\,\frac{a^{2}}{3\sqrt{3}} \nonumber\\
&&= M\left[(\ell+\tfrac12)\,\Omega_c
-i\,(n+\tfrac12)\,\lambda\right],
\label{eq:eikonalqnm}
\end{eqnarray}
in agreement with the angular velocity $\Omega_c$ and the Lyapunov exponent $\lambda$ of the circular photon orbit. The relation of Ref.~\cite{Cardoso:2008bp}, derived for asymptotically flat spacetimes, therefore holds for the scalar field in this background, with corrections of order $1/\ell$ from $\ell_{\mathrm{eff}}$. This does not need to hold for other perturbations or other gravity theories~\cite{Konoplya:2017}, and it is a statement about test fields only, since the monopole background is not a vacuum solution.

Both the oscillation frequency and the damping rate decrease with $\mu$, by the factors $a^{3/2}$ and $a^{2}$, respectively. The damping time $1/|\mathrm{Im}\,\omega|=3\sqrt{3}M/[(n+\tfrac12)a^{2}]$ therefore grows with the monopole charge, and the black hole rings longer than a Schwarzschild black hole of the same $M$. A similar decrease of both quantities with the monopole parameter has been reported for bumblebee black holes with a global monopole~\cite{Malik:2023}. Table~\ref{tab:qnm} lists the exact $\ell=0$ values from Eq.~\eqref{eq:qnmmap} and the eikonal estimates for $\ell=2$. For $\mu=0$ the eikonal estimate $0.4811-0.0962\,i$ is close to the exact Schwarzschild value of the $\ell=2$ mode, which is about $0.4836-0.0968\,i$~\cite{Konoplya:2011}.

\begin{table}[t]
    \caption{Fundamental ($n=0$) quasinormal frequencies $\omega M$ of a test scalar field for $M=1$. The $\ell=0$ values follow exactly from Eq.~\eqref{eq:qnmmap}, and the $\ell=2$ values are the eikonal estimates of Eq.~\eqref{eq:eikonalqnm}.}
    \label{tab:qnm}
    \begin{ruledtabular}
    \begin{tabular}{cccc}
        $\mu$ & $a^{2}$ & $\ell=0$: $\mathrm{Re}$, $-\mathrm{Im}$ & $\ell=2$ (eikonal): $\mathrm{Re}$, $-\mathrm{Im}$ \\
        \hline
        0.00 & 1.0000 & 0.1105, 0.1049 & 0.4811, 0.0962 \\
        0.05 & 0.8783 & 0.0971, 0.0921 & 0.4365, 0.0845 \\
        0.10 & 0.5605 & 0.0619, 0.0588 & 0.3117, 0.0539 \\
        0.15 & 0.1888 & 0.0209, 0.0198 & 0.1378, 0.0182 \\
        0.18 & 0.0345 & 0.0038, 0.0036 & 0.0385, 0.0033 \\
    \end{tabular}
    \end{ruledtabular}
\end{table}

\begin{figure*}[t]
    \centering
    \includegraphics[width=0.9\textwidth]{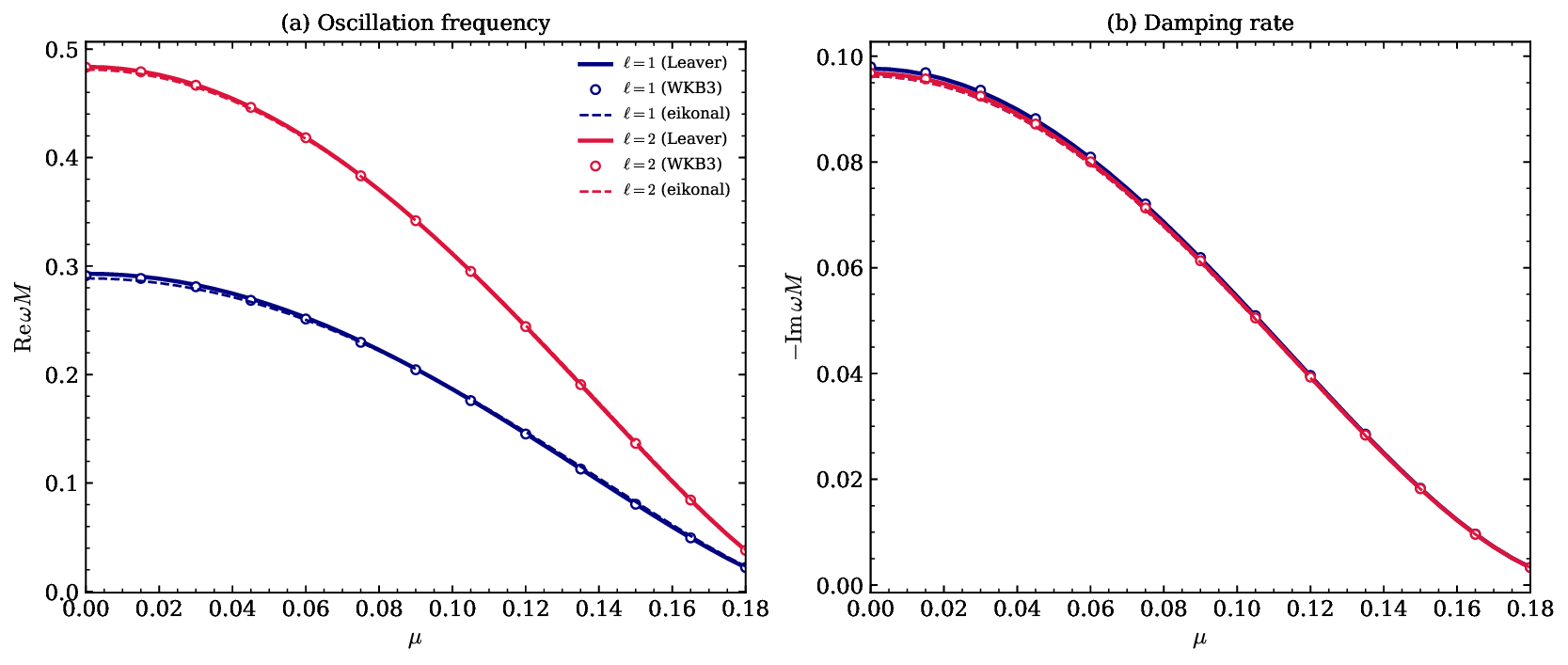}
    \caption{Fundamental ($n=0$) quasinormal frequencies of a test scalar field for $M=1$ as functions of the monopole parameter $\mu$, for $\ell=0,1,2$. \textit{Left panel:} real part $\mathrm{Re}\,\omega M$. \textit{Right panel:} damping rate $-\mathrm{Im}\,\omega M$. Solid curves show the exact values from Eq.~\eqref{eq:qnmmap} computed with Leaver's continued fraction, open circles show third-order WKB values computed directly for the potential of Eq.~\eqref{eq:qnmV}, and dashed curves show the eikonal estimate of Eq.~\eqref{eq:eikonalqnm}.}
    \label{fig:qnm}
\end{figure*}

Figure~\ref{fig:qnm} shows the frequencies as functions of $\mu$. All the curves decrease as the monopole charge grows and vanish as $\mu\to1/\sqrt{8\pi}$, because Eq.~\eqref{eq:qnmmap} contains the factor $a^{2}$ and $\ell_{\mathrm{eff}}$ grows only as $a^{-1/2}$, so for large $\ell$ the real part tends to zero like $a^{3/2}$ and the damping rate like $a^{2}$. For $\ell=0$ the solid curves are the Schwarzschild values multiplied by $a^{2}$, and the eikonal estimate is least accurate there, since for $\mu=0$ it gives $0.0962$ for both the real part and the damping rate, against $0.1105$ and $0.1049$. For larger $\ell$ the eikonal curves approach the exact ones, with corrections of order $1/\ell$ from the shift to $\ell_{\mathrm{eff}}$. The open circles are obtained directly from the potential without the mapping, so they provide an independent check of the exact curves.

\section{Results and discussion}
\label{sec:discussion}

\subsection{Summary of the results}

We studied the geodesic structure, the shadow and the quasinormal modes of the Schwarzschild black hole with a global monopole charge. All results depend on the monopole parameter only through $a=1-8\pi\mu^{2}$, and they are collected in Table~\ref{tab:summary}. A finite horizon exists only for $\mu<1/\sqrt{8\pi}\approx0.1995$ (Sec.~\ref{sec:spacetime}), and as $\mu$ approaches this limit the horizon radius diverges while the surface gravity vanishes. For $\mu=0.10$, for example, $a\approx0.749$, so that $r_h\approx2.67M$, $r_{\mathrm{ph}}\approx4.01M$, $r_{\mathrm{ISCO}}\approx8.01M$, $b_c\approx8.02M$, $R_{\mathrm{sh}}\approx6.94M$, and the Lyapunov exponent of the photon orbit is reduced to $\lambda M\approx0.108$, compared with $0.192$ in general relativity.

\begin{table*}[t]
    \caption{Main results, with $a=1-8\pi\mu^{2}$. The last column gives the factor by which each quantity differs from its Schwarzschild value.}
    \label{tab:summary}
    \begin{ruledtabular}
    \begin{tabular}{llcc}
        Quantity & Expression & Schwarzschild ($\mu=0$) & Factor \\
        \hline
        Horizon radius & $r_h=2M/a$ & $2M$ & $a^{-1}$ \\
        Surface gravity & $\kappa=a^{2}/(4M)$ & $1/(4M)$ & $a^{2}$ \\
        Photon sphere & $r_{\mathrm{ph}}=3M/a$ & $3M$ & $a^{-1}$ \\
        ISCO radius & $r_{\mathrm{ISCO}}=6M/a$ & $6M$ & $a^{-1}$ \\
        ISCO energy & $E_{\mathrm{ISCO}}=\sqrt{8a/9}$ & $\sqrt{8/9}$ & $a^{1/2}$ \\
        ISCO angular momentum & $L_{\mathrm{ISCO}}=2\sqrt{3}M/a$ & $2\sqrt{3}M$ & $a^{-1}$ \\
        Critical impact parameter & $b_c=3\sqrt{3}M/a^{3/2}$ & $3\sqrt{3}M$ & $a^{-3/2}$ \\
        Photon-orbit angular velocity & $\Omega_c=a^{3/2}/(3\sqrt{3}M)$ & $1/(3\sqrt{3}M)$ & $a^{3/2}$ \\
        Photon-orbit Lyapunov exponent & $\lambda=a^{2}/(3\sqrt{3}M)$ & $1/(3\sqrt{3}M)$ & $a^{2}$ \\
        Ratio $\lambda/\Omega_c$ & $\sqrt{a}$ & $1$ & $a^{1/2}$ \\
        Shadow radius (distant observer) & $R_{\mathrm{sh}}=3\sqrt{3}M/a$ & $3\sqrt{3}M$ & $a^{-1}$ \\
        Photon-ring demagnification & $e^{-\pi\sqrt{a}}$ & $e^{-\pi}$ & --- \\
        Eikonal QNM (real, imaginary part) & $(\ell+\tfrac12)\,a^{3/2},\;(n+\tfrac12)\,a^{2}$ & see text & $a^{3/2},\;a^{2}$ \\
    \end{tabular}
    \end{ruledtabular}
\end{table*}

The simple powers of $a$ in Table~\ref{tab:summary} follow from the fact that the metric is Schwarzschild with the mass $\hat M=M/a^{3/2}$, a rescaled time $\hat t=\sqrt{a}\,t$ and a solid-angle deficit (Sec.~\ref{sec:null}), which is the form originally discussed in Refs.~\cite{Barriola:1989hx,Dadhich:1997}. Radii, angular momenta and the ISCO are therefore rescaled versions of the Schwarzschild values, and the scaling of the surface gravity, $\kappa\propto a^{2}$, agrees with the scaling of the Hawking temperature reported in Ref.~\cite{Dadhich:1997}. Since these results follow from the mapping, the more informative quantities are those that are not simple rescalings of $M$. Three results are of this kind.
\begin{itemize}
    \item The ratio $\lambda/\Omega_c=\sqrt{a}<1$, so the equality $\lambda=\Omega_c$ of Schwarzschild (and of Schwarzschild--de Sitter) is broken, because $\lambda$ picks up the factor $\sqrt{a}$ from the time rescaling $\hat t=\sqrt{a}\,t$, whereas $\Omega_c=d\phi/dt$ does not, since its factor $\sqrt{a}$ is absorbed by the solid-angle deficit. The same ratio fixes the photon-ring demagnification $e^{-\pi\sqrt{a}}$, which equals $0.066$ for $\mu=0.10$ against $0.043$ in general relativity, so that successive photon sub-rings are less demagnified. This is a signature that does not depend on the overall size of the shadow.
    \item The shadow radius $R_{\mathrm{sh}}=b_c\sqrt{f(\infty)}=3\sqrt{3}M/a$ depends on the observer, because $f(\infty)=a\neq1$ changes the normalization of the static observer's proper time. This is a feature of the non-flat asymptotics, and it is not contained in the vacuum Schwarzschild solution.
    \item In the quasinormal spectrum, the monopole enters through the shifted multipole $\ell_{\mathrm{eff}}(\ell_{\mathrm{eff}}+1)=\ell(\ell+1)/a$ in Eq.~\eqref{eq:qnmmap}, so only the $\ell=0$ spectrum is an exact rescaling of the Schwarzschild one.
\end{itemize}

For timelike geodesics, circular orbits exist only outside the photon sphere $r_{\mathrm{ph}}=3M/a$ and are stable only beyond $r_{\mathrm{ISCO}}=6M/a$. The Lyapunov exponent $\lambda^{2}=M(6M-ar_c)/r_c^{4}$ is positive in the unstable band $3M/a<r_c<6M/a$, which moves outward as $\mu$ grows, and the radial frequency satisfies $\omega_r^{2}/\Omega^{2}=a-6M/r_c$. The effective-potential curves (Fig.~\ref{fig:Vtimelike}) show that a larger angular momentum $L_{\mathrm{ISCO}}=2\sqrt{3}M/a$ is needed for stable orbits, and that the potential tends to $a$, not to $1$, at infinity. For null geodesics the potential has a single maximum at $r_{\mathrm{ph}}$, so every circular photon orbit is unstable, with $\lambda=a^{2}/(3\sqrt{3}M)$, and the instability time scale $1/\lambda$ grows with $\mu$. The photon trajectories (Fig.~\ref{fig:nullorbits}) show capture for $b<b_c$, scattering for $b>b_c$ and winding around the photon sphere for $b\simeq b_c$, with a capture region that grows as $b_c\propto a^{-3/2}$. The timelike and null Lyapunov exponents join continuously at the photon sphere.

Table~\ref{tab:comparison} shows how the monopole differs from other solutions. In Reissner--Nordstr\"om the charge moves the photon sphere inward, while the monopole moves it outward. In Schwarzschild--de Sitter the photon sphere stays at $3M$ and only $b_c$ and $\lambda$ change, and in the Schwarzschild-like bumblebee solution~\cite{Casana:2018} only $\lambda/\Omega_c$ differs from general relativity. The monopole is the only one among these in which $r_{\mathrm{ph}}$ and $b_c$ change together while the ratio $r_{\mathrm{ph}}/r_h=3/2$ stays fixed. The reduction of both the oscillation frequency and the damping rate with the monopole parameter agrees with the trend reported for bumblebee black holes with a global monopole~\cite{Malik:2023}.

\subsection{Observational implications}

Comparing the shadow deviation $\delta=1/a-1$ with the EHT results for Sgr A*~\cite{EHT:SgrAVI} and M87*~\cite{EHT:M87VI} gives the one-sided $95\%$ limits $\mu\lesssim0.068$ (Sgr A*, VLTI prior), $0.074$ (Sgr A*, Keck prior) and $0.099$ (M87*), as in Table~\ref{tab:EHT}. These correspond to $a\gtrsim0.88$, $0.86$ and $0.75$. The photon ring~\cite{Gralla:2019} and the eikonal quasinormal modes provide two further, independent, handles, because they depend on $\lambda/\Omega_c$ and on the rescaled frequencies. For a monopole produced at the grand-unification scale, the parameter $8\pi\mu^{2}$ is expected to be very small~\cite{Barriola:1989hx}, so the present limits are far from this regime, and the large values of $\mu$ used in the figures serve to display the trends.

\subsection{Limitations}

\begin{itemize}
    \item The EHT limits assume that $M$ is the mass inferred from stellar dynamics. In a spacetime that is not asymptotically flat this identification is not unique, and since the shadow size alone cannot separate $\mu$ from a rescaling of the mass, the limits are model-dependent estimates. A full analysis would repeat the EHT calibration of the ring-to-shadow ratio for this metric.
    \item The quasinormal modes are those of a test scalar field. The monopole background is not a vacuum solution, so gravitational perturbations would require the field equations of the underlying matter, and the geodesic--QNM link is known to fail for some perturbations in other theories~\cite{Konoplya:2017}.
    \item The black hole is non-rotating, while M87* and Sgr A* are expected to rotate. The observational limits therefore have an additional systematic uncertainty.
    \item The frequencies and Lyapunov exponents are defined with respect to the coordinate time $t$. Quantities measured by a static observer differ by the factor $\sqrt{a}$, and efficiencies derived from $E_{\mathrm{ISCO}}$ require a specification of the asymptotic normalization.
\end{itemize}

\section{Conclusions}
\label{sec:conclusions}

We analyzed the stability of timelike and null geodesics of the Schwarzschild black hole with a global monopole charge, and we extended the analysis to the black hole shadow and to the quasinormal modes of a test scalar field. We found the following.
\begin{enumerate}
    \item A horizon exists only for $\mu<1/\sqrt{8\pi}$, with $r_h=2M/a$ and $\kappa=a^{2}/(4M)$, where $a=1-8\pi\mu^{2}$.
    \item Timelike circular orbits exist for $r_c>3M/a$ and are stable for $r_c>6M/a$. The Lyapunov exponent $\lambda^{2}=M(6M-ar_c)/r_c^{4}$ vanishes at the ISCO, whose parameters are $r_{\mathrm{ISCO}}=6M/a$, $E_{\mathrm{ISCO}}=\sqrt{8a/9}$ and $L_{\mathrm{ISCO}}=2\sqrt{3}M/a$.
    \item Null circular orbits exist only at the photon sphere $r_{\mathrm{ph}}=3M/a$, where they are unstable for every $\mu$, with $b_c=3\sqrt{3}M/a^{3/2}$ and $\lambda=a^{2}/(3\sqrt{3}M)$. The ratio $\lambda/\Omega_c=\sqrt{a}$ differs from the Schwarzschild value $1$.
    \item The metric is Schwarzschild with mass $M/a^{3/2}$, a rescaled time and a solid-angle deficit. This explains the scalings of the radii, and it gives the shadow radius $3\sqrt{3}M/a$, the photon-ring demagnification $e^{-\pi\sqrt{a}}$ and the exact relation $\omega M=a^{2}\omega_{\mathrm{S}}(\ell_{\mathrm{eff}})$ between the quasinormal modes of the two spacetimes.
    \item The eikonal quasinormal frequencies, $(\ell+\tfrac12)a^{3/2}/(3\sqrt{3}M)$ for the real part and $(n+\tfrac12)a^{2}/(3\sqrt{3}M)$ for the damping rate, agree with $\Omega_c$ and $\lambda$, so the correspondence of Ref.~\cite{Cardoso:2008bp} holds for the scalar field in this non-flat background.
    \item Under the assumption that $M$ is the dynamical mass, the EHT shadow measurements give $\mu\lesssim0.068$ from Sgr A* (VLTI prior) and $\mu\lesssim0.099$ from M87* at $95\%$.
\end{enumerate}
The monopole charge enlarges the horizon, the photon sphere, the ISCO and the shadow, and it lowers the instability rate of the photon orbit and the frequencies and damping rates of the quasinormal modes. Several parts of the analysis could be developed further: the numerical solution of the scalar perturbation equation beyond the eikonal limit, a rotating generalization, the deflection angle and strong lensing, and the calibration of the shadow constraints for this spacetime.

\begin{acknowledgments}
The author acknowledges the support and resources
used in conducting this research.
\end{acknowledgments}


\end{document}